\documentclass[journal,10pt,twoside]{IEEEtran}

\IEEEoverridecommandlockouts

\usepackage[T1]{fontenc}
\usepackage[utf8]{inputenc}
\usepackage{graphicx}
\usepackage{amsmath,amssymb,amsfonts,amsthm,mathtools}
\usepackage{bm}
\usepackage[ruled,linesnumbered]{algorithm2e}
\usepackage{balance}
\usepackage{cite}
\usepackage{enumerate}
\usepackage{etoolbox}
\usepackage{multirow}
\usepackage{multicol}
\usepackage{ragged2e}
\usepackage{tikz}
\usepackage{varwidth}
\usepackage{xspace}
\usepackage{xcolor}
\usepackage{mathrsfs}
\usepackage{hyperref}
\usepackage{pgfplots}
\usepgfplotslibrary{groupplots}
\pgfplotsset{compat=1.18}
\hypersetup{
    colorlinks=true,
    linkcolor=blue,
    citecolor=blue,
    urlcolor=blue
}
\allowdisplaybreaks

\DeclareUnicodeCharacter{2212}{-}

\newcommand{\norm}[1]{\left\lVert #1 \right\rVert}
\newcommand{\herm}{^{\mathsf{H}}}
\newcommand{\trans}{^{\mathsf{T}}}

\DeclareMathOperator{\tr}{\mathsf{tr}}

\DeclareMathOperator{\minimize}{minimize}
\DeclareMathOperator{\maximize}{maximize}
\DeclareMathOperator{\st}{subject~to}

\makeatletter
\pretocmd{\@bibitem}{\color{black}\csname keycolor#1\endcsname}{}{}
\newcommand{\citecolor}[1]{\@namedef{keycolor#1}{\color{red}}}
\makeatother
\begin{document}

\title{Max--Min Rate Optimization for WDMA-Based Pinching-Antenna-Aided ISAC Systems}

\author{Prajwalita Saikia,~\IEEEmembership{Member,~IEEE},
        Vaibhav Kumar,~\IEEEmembership{Member,~IEEE},
        and~Mark F. Flanagan,~\IEEEmembership{Senior~Member,~IEEE}%
	\thanks{Prajwalita Saikia and Mark F. Flanagan are with the School of Electrical and Electronic Engineering, University College Dublin, Belfield, Dublin 4, D04 V1W8 Ireland (e-mail: prajwalita.saikia@ucd.ie; mark.flanagan@ieee.org).}%
\thanks{Vaibhav Kumar is with the Engineering Division, New York University Abu Dhabi, Abu Dhabi, UAE (e-mail: vaibhav.kumar@ieee.org).}%
}

\maketitle

\begin{abstract}
This paper investigates the design of a pinching antenna (PA) aided integrated sensing and communication (ISAC) system which uses waveguide-division multiple access (WDMA) for joint multiuser communication and sensing. Each user is assigned a dedicated transmit waveguide equipped with multiple PAs, while all transmit waveguides simultaneously illuminate a common sensing target.
The reflected signal is collected by multiple PAs deployed along the receive waveguides. An optimization problem is formulated to maximize the minimum user communication rate by jointly designing the transmit and receive PA position and the power allocation. To address this non-convex optimization problem, an
alternating optimization (AO) method combining penalty dual decomposition (PDD)-based PA position optimization and bisection-based power allocation is developed to
    maximize the minimum user rate subject to the target localization Cram\'er--Rao bound (CRB), transmit power, and physical PA deployment constraints.
Simulation results indicate that joint optimization of both PA placement and power allocation yields a favorable trade-off and achieves a minimum user rate of 2.2$\times$–8.8$\times$ higher than that of the baseline schemes based on fixed PA positions and conventional antennas.
Furthermore, additional receive waveguides are particularly beneficial under stringent sensing requirements, whereas
longer waveguides help to alleviate performance degradation in
larger deployment regions.

\end{abstract}


\IEEEpeerreviewmaketitle

\section{Introduction}
\label{sec:Introduction}
Integrated sensing and communication (ISAC) is emerging as a key technology for future sixth-generation (6G) wireless networks to support applications such as autonomous transport, smart manufacturing, and extended reality, which require {high data rates} with accurate sensing and localization capabilities~\cite{11501927}. {ISAC enables communication and sensing functions to be integrated within a unified system, allowing them to share spectrum, hardware, and signal processing resources}~\cite{11436123}. This integration can improve spectral and energy efficiency while reducing hardware complexity and deployment costs. 

The development of ISAC is further {supported} by advances in {reconfigurable surfaces and antenna systems} such as reconfigurable intelligent surfaces (RISs), {fluid antennas}, and movable antennas (MAs)~\cite{11436123, 10643473}. Unlike conventional {fixed-position} antenna (FPA) systems, 
MA technology enables the dynamic adjustment of antenna positions within a predefined region, whereas RISs modify the wireless propagation environment by adjusting the electromagnetic response of their reflecting elements. {Both technologies provide additional degrees of freedom to enhance spatial diversity, suppress interference, and improve communication and sensing performance.}

Despite their flexibility, these architectures have key limitations: {RIS-assisted links}~\cite{9086766} {can experience multiplicative path loss}, while fluid~\cite{9264694} and movable antennas~\cite{11436123} are typically confined to apertures of only a few wavelengths, mainly mitigating {small-scale} fading rather than {large-scale} propagation losses. To address this challenge, the pinching antenna system (PASS), initially developed by NTT DOCOMO~\cite{suzuki2022pinching}, employs a {low-loss} dielectric waveguide with sliding or selectively activated pinching antennas (PAs). Compared with MA, PAs can be positioned over {meter-scale} waveguides, allowing the radiation points to be placed closer to users and sensing targets providing a larger degree of spatial reconfigurability~\cite{11222687, 11169486}.

{Early studies of communication-only PASS examined how transmit PA placement affects downlink performance. On a single transmit waveguide,~\cite{10896748} optimized PA positions to maximize the single-user rate with equal power per PA, while~\cite{10981775} characterized how PA count and spacing affect array gain. For multiuser downlink systems with multiple transmit waveguides,~\cite{11202577,11263923} jointly optimized PA configurations and transmit beamforming to minimize power subject to user rate requirements. Other studies considered both uplink and downlink, maximizing the multiuser sum rate in~\cite{11223640} and characterizing the capacity region of a single waveguide in~\cite{11358830}.}

{For PASS-aided sensing-only systems,~\cite{11111701} jointly optimized transmit PA positions and waveforms to minimize a multi-target Cram\'er--Rao bound (CRB), while~\cite{11509309} used a Bayesian CRB to study the tradeoff between transmit power and localization accuracy given prior information on target locations. At the same time, for PASS-aided ISAC systems,~\cite{11122551} maximized the downlink sum rate for users sharing a transmit waveguide through time-division multiple access. Using multiple transmit waveguides,~\cite{11587346} minimized the target localization CRB subject to user quality-of-service (QoS) constraints, while~\cite{11274872} derived range and direction CRBs for a single transmit waveguide. For one user and one target,~\cite{11414134} characterized the communication--sensing rate region. In~\cite{11432471}, activating different transmit PAs across time slots varied the target illumination angle to reduce sensing outage under a communication-rate requirement. It is noteworthy that for sensing,~\cite{11111701},~\cite{11587346},~\cite{11274872}, and~\cite{11432471} used fixed receive structures,~\cite{11509309} and~\cite{11414134} used a single receive waveguide with an adjustable PA, and~\cite{11122551} imposed a target illumination constraint without explicitly modeling echo reception.}

{Separate transmit (Tx) and receive (Rx) waveguides allow the PA positions used for target illumination and echo reception to be configured independently~\cite{11197530}. Using one Tx/Rx waveguide pair,~\cite{shan2026} characterized the tradeoff between the minimum rate at which all users could decode a common multicast message and the Bayesian CRB for target localization. A single Tx/Rx waveguide pair was also considered for multiuser ISAC in~\cite{11597999}. With one PA per Tx and Rx waveguide,~\cite{11212813} optimized Tx PA positions and beamforming to maximize a single user's rate under a radar signal-to-noise ratio (SNR) constraint for target detection. For a dual-waveguide system in which the communication user was also the sensing target,~\cite{pakravan2026dual} jointly optimized Tx and Rx PA positions and transmit power to maximize the aggregate communication rate under sensing-SNR and localization-CRB constraints. For multiple users and targets,~\cite{geng2026segmented} jointly optimized PA positions and beamforming in a segmented-waveguide system to minimize the target-localization CRB. Other multi-waveguide studies considered transmit PA placement and signal design with fixed receive arrays~\cite{11424157,11494029,11586698}, secure ISAC~\cite{11303890,11478635}, and waveguide mode selection with at most one active PA per waveguide~\cite{zhao2026pinchingantennaassistedisacwaveguide}. In a distributed system with one Tx waveguide and multiple Rx waveguides,~\cite{11303725} jointly optimized PA positions and receive beamforming to maximize the sensing signal-to-interference-plus-noise ratio (SINR). The objectives studied include a common multicast rate~\cite{shan2026}, a single user's rate~\cite{11212813,pakravan2026dual}, or localization-CRB minimization for multiple users~\cite{geng2026segmented}.}

{When a PASS-ISAC system serves multiple users with independent data streams, the assignment of streams to waveguides determines how inter-user interference can be controlled. Waveguide division multiple access (WDMA) assigns each user a dedicated transmit waveguide~\cite{11435305}. For communication-only WDMA, PA positions and transmit powers have been optimized to maximize the downlink sum rate~\cite{11435305} or improve rate fairness~\cite{11586684,11673043}. In WDMA-based ISAC, these same variables govern the interference at each user and the field incident on the target, while the Rx PA positions determine the geometry of the echo measurements. The resulting design question is what minimum rate can be guaranteed across the independent user streams for a prescribed target-localization CRB.}

Motivated by these observations, {we jointly optimize} the transmit and receive PA positions and the per-waveguide transmit powers {to maximize the minimum user rate subject to a target-localization CRB threshold,} a total transmit power budget, and PA deployment constraints. {We develop an alternating optimization (AO) algorithm for the PA positions and transmit powers. For fixed transmit powers, we approximate the} minimum user rate {with a} smooth surrogate {and use} penalty dual decomposition (PDD) {to incorporate} the CRB constraint {into} an augmented Lagrangian{. We update} the transmit and receive PA positions {sequentially using} projected gradient ascent with backtracking line search{, subject to} the waveguide boundaries and minimum PA spacing{. For fixed PA positions, we optimize the} power allocation {by bisection on the} common SINR threshold. Furthermore, we provide a convergence proof and complexity analysis of the proposed algorithm.

Finally, numerical results demonstrate that the PA position optimization is the key factor in improving performance, significantly enhancing user fairness through improved channel conditions and reduced interference, while transmit power optimization yields a further {average} minimum rate gain of about 16\% {over position-only optimization with equal power allocation}. The optimized PA placement {improves the minimum user rate while satisfying the localization CRB constraint}. {In the illustrated deployment, the optimized PA positions differ from their initial values by only a few millimeters.} The proposed PA-aided ISAC system {achieves an average minimum user rate of $2.2$ to $8.8$ times that of the baseline schemes}. Furthermore, the impacts of sensing threshold requirement, waveguide configuration, number of users, number of PAs, waveguide length and deployment dimensions on system performance are investigated. The results highlight the benefits of jointly optimizing transmit and receive PA positions and power allocation for communication and sensing.

\textbf{Organization and Notations:}
The remainder of this paper is organized as follows. Section \ref{sec:system_model} introduces the system model for the PASS-enabled ISAC system, Section \ref{sec:problem_formulation} formulates the joint optimization problem. Section \ref{sec:proposed_solution} develops the proposed AO algorithm, which decomposes the problem into power allocation and PA position optimization subproblems. Section \ref{sec:numerical_results} presents the numerical results and Section \ref{sec:conclusion} concludes the paper.

Throughout this paper, scalars, vectors, matrices and sets are denoted by regular, bold-face lower-case, and bold-face upper-case letters, and calligraphic letters, respectively. The sets of real and complex numbers are denoted by $\mathbb{R}$ and $\mathbb{C}$, respectively. The transpose, inverse, and trace are denoted by $(\cdot)^{\mathsf{T}}$,  $(\cdot)^{-1}$, and $\mathrm{tr}(\cdot)$, respectively. The notation $\vert{}\cdot\vert{}$ and $\Vert{}\cdot\Vert{}_2$ represents the modulus of a complex number and the Euclidean norm, respectively. An identity matrix of size $M \times M$ is denoted by $\mathbf{I}_M$, and $\mathbf{0}$ represents an all-zero vector or matrix of appropriate dimensions. The statistical expectation operator is denoted by $\mathbb{E}\{\cdot\}$, and $\mathcal{CN}(\mu, \sigma^2)$ refers to the circularly symmetric complex Gaussian distribution with mean $\mu$ and variance $\sigma^2$. The gradient operator with respect to a matrix $\mathbf{X}$ is denoted by $\nabla_{\mathbf{X}}$, while $\frac{\partial}{\partial \boldsymbol{\xi}^{\mathsf{T}}}$ and $\frac{\partial^2}{\partial x \partial \boldsymbol{\xi}^{\mathsf{T}}}$ represent the first-order and second-order partial derivatives, respectively. Finally, $\Pi_{\mathcal{F}}(\cdot)$ denotes the orthogonal projection operator onto the set $\mathcal{F}$.

\section{System Model}
\label{sec:system_model}

\begin{figure}
	\centering
	\includegraphics[width=0.85\linewidth]{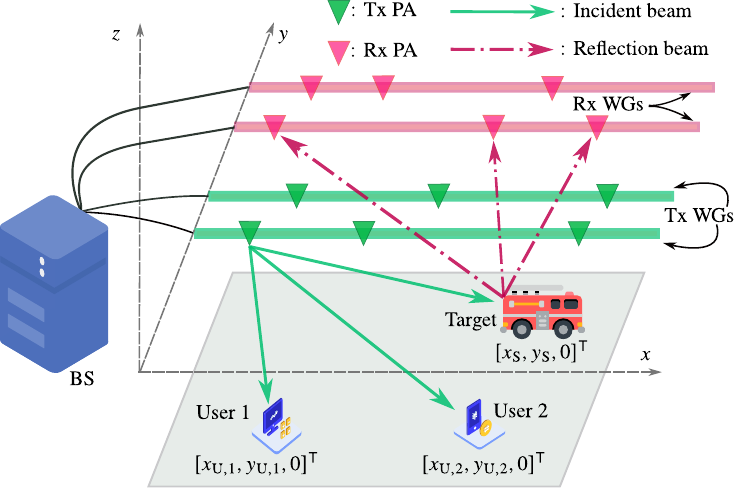}
	\caption{Pinching antenna-aided ISAC system.}
	\label{fig:SysMod}
\end{figure}

This section introduces the {model for the proposed PA-enabled ISAC system}, which uses WDMA for joint multiuser communication and sensing. We consider a base station (BS) equipped with $M_{\mathrm{T}}$ transmit dielectric waveguides that simultaneously serve {$K = M_{\mathrm{T}}$ single-antenna} downlink communication users via WDMA\footnote{{We assume a one-to-one mapping between transmit waveguides and communication users for the proposed WDMA architecture. Scenarios with unequal numbers of users and waveguides can be {\color{black}accommodated} via user scheduling {\color{black}or} waveguide selection.}} while sensing a point target\footnote{{We focus on single{-}target sensing for simplicity. {An extension to} multi{-}target setups {would require} incorporating multi{-}target echo signals and expanding the sensing constraints.}}, as illustrated in Fig.~\ref{fig:SysMod}. {\color{black}The $m$-th} transmit waveguide, equipped with $N_{\mathrm{T}}$ {movable} PAs, carries a single data stream and delivers it to {\color{black}user $m$} through pinching beamforming. To collect target echoes, $M_{\mathrm{R}}$ dedicated receive waveguides are deployed, each equipped with $N_{\mathrm{R}}$ movable PAs. {Both transmit and receive PAs are modeled as passive waveguide apertures. While the transmit PAs couple the guided signals into free space, the receive PAs couple the incident echo signals into the guided mode of the corresponding receive waveguide.} {\color{black}The coupled echo signals propagate to the feed point of the receive waveguide and are observed by} the single RF chain connected to that waveguide.

The transmit and receive waveguides are indexed by $\mathcal{M}_{\mathrm{T}} \triangleq \{1, 2, \ldots, M_{\mathrm{T}}\}$ and $\mathcal{M}_{\mathrm{R}} \triangleq \{1, 2, \ldots, M_{\mathrm{R}}\}$, respectively, while the transmit and receive PAs {on each type of waveguide} are indexed by $\mathcal{N}_{\mathrm{T}} \triangleq \{1, 2, \ldots, N_{\mathrm{T}}\}$ and $\mathcal{N}_{\mathrm{R}} \triangleq \{1, 2, \ldots, N_{\mathrm{R}}\}$, respectively. A three-dimensional (3D) Cartesian coordinate system is defined to characterize the system geometry. All transmit waveguides are assumed to run parallel to the $x$-axis at a uniform height $z_{\mathrm{T}}$ above the ground plane, while all receive waveguides are likewise oriented parallel to the $x$-axis at height $z_{\mathrm{R}}$. The transmit waveguides are spaced along the $y$-axis, with the $m$-th transmit waveguide located at a fixed $y$-coordinate $y_{\mathrm{T},m}$. Similarly, the $k$-th receive waveguide is positioned at the fixed $y$-coordinate $y_{\mathrm{R},k}$. Both the communication users and the sensing target are assumed to be situated on the ground plane, i.e., at $z = 0$. The location of user $i \in \mathcal{M}_{\mathrm{T}}$ is denoted by $\mathbf{r}_{\mathrm{U},i} = [x_{\mathrm{U},i}, y_{\mathrm{U},i}, 0]\trans$. The unknown {\color{black}two-dimensional (2D)} target-coordinate vector is denoted by $\boldsymbol{\xi} = [x_{\mathrm{S}}, y_{\mathrm{S}}]\trans$.

{\color{black}The considered sensing scenario is motivated by the object detection and tracking use cases in 3GPP~\cite{3GPP_TS_22_137}, such as tracking automated guided vehicles within a factory. We assume that} a nominal target location $\boldsymbol{\xi}_0$ {\color{black}is available from} prior tracking or coarse localization. Accordingly, the Fisher information matrix (FIM) and CRB introduced later are evaluated at $\boldsymbol{\xi}_0$ {\color{black}when optimizing the system parameters.}

On the transmit side, the position of the $n$-th PA mounted on the $m$-th transmit waveguide is given by \(\mathbf{r}_{\mathrm{T},m,n} = [x_{\mathrm{T},m,n}, y_{\mathrm{T},m}, z_{\mathrm{T}}]\trans\), where $x_{\mathrm{T},m,n}$ denotes the adjustable position of the PA along the waveguide. {The RF signal generated at the BS is injected into the \(m\)-th transmit waveguide through a feed point, whose position is given by $\mathbf{r}_{\mathrm{T},m,0} = [0, y_{\mathrm{T},m}, z_{\mathrm{T}}]\trans$}. On the receive side, the position of the $n$-th PA on the $k$-th receive waveguide is expressed as \(\mathbf{r}_{\mathrm{R},k,n} = [x_{\mathrm{R},k,n}, y_{\mathrm{R},k}, z_{\mathrm{R}}]\trans\), where $x_{\mathrm{R},k,n}$ represents the adjustable coordinate along the receive waveguide. {\color{black}The feed point of the $k$-th receive waveguide is located at $\mathbf{r}_{\mathrm{R},k,0} = [0, y_{\mathrm{R},k}, z_{\mathrm{R}}]\trans$.} For compact notation, we define $\mathbf{x}_{\mathrm{T},m} = [x_{\mathrm{T},m,1}, x_{\mathrm{T},m,2}, \ldots, x_{\mathrm{T},m,N_{\mathrm{T}}}]\trans$ and $\mathbf{x}_{\mathrm{R},k} = [x_{\mathrm{R},k,1}, x_{\mathrm{R},k,2}, \ldots, x_{\mathrm{R},k,N_{\mathrm{R}}}]\trans$ as the PA-position vectors on the $m$-th transmit waveguide and the $k$-th receive waveguide, respectively. The aggregate transmit- and receive-side PA position matrices are defined as $\mathbf{X}_{\mathrm{T}} \triangleq [\mathbf{x}_{\mathrm{T},1}, \mathbf{x}_{\mathrm{T},2}, \ldots, \mathbf{x}_{\mathrm{T},M_{\mathrm{T}}}] \in \mathbb{R}^{N_{\mathrm{T}} \times M_{\mathrm{T}}}$ and $\mathbf{X}_{\mathrm{R}} \triangleq [\mathbf{x}_{\mathrm{R},1}, \mathbf{x}_{\mathrm{R},2}, \ldots, \mathbf{x}_{\mathrm{R},M_{\mathrm{R}}}] \in \mathbb{R}^{N_{\mathrm{R}} \times M_{\mathrm{R}}}$, respectively.

\subsection{Signal and Channel Models}
\label{subsec:signal_channel_models}

We adopt a narrowband quasi-static channel model over a coherent sensing interval comprising $L$ consecutive communication symbol periods, indexed by $\mathcal{L} \triangleq \{1, 2, \ldots, L\}$. The communication and sensing channels and the target location are assumed to remain invariant over this interval. Let $\mathbf{s}[\ell] \triangleq [s_1[\ell], s_2[\ell], \ldots, s_{M_{\mathrm{T}}}[\ell]]\trans \in \mathbb{C}^{M_{\mathrm{T}} \times 1}$ denote the communication-symbol vector transmitted during symbol period $\ell \in \mathcal{L}$. We assume independent Gaussian signaling, i.e., $s_m[\ell] \sim \mathcal{CN}(0, 1)$ independently across the transmit waveguides and symbol periods. Consequently, \(\mathbb{E}\{\mathbf{s}[\ell]\} = \mathbf{0}\) and \(\mathbb{E}\{\mathbf{s}[\ell]\mathbf{s}\herm[\ell]\} = \mathbf{I}_{M_{\mathrm{T}}}\) for all \(\ell \in \mathcal{L}\).

Let $p_m {\color{black} \geq 0}$ represent the {\color{black}average transmit} power allocated to waveguide $m$. The {\color{black}vector of signals radiated by the PAs on the} $m$-th waveguide into free space is expressed as \(\mathbf{s}_m^{\mathrm{rad}}[\ell] = \sqrt{p_m}\mathbf{v}_{\mathrm{T},m}(\mathbf{x}_{\mathrm{T},m})s_m[\ell]\), where \(\mathbf{v}_{\mathrm{T},m}(\mathbf{x}_{\mathrm{T},m}) \in \mathbb{C}^{N_{\mathrm{T}} \times 1}\) denotes the normalized {transmit beamformer} induced by the PA positions. Following the standard PASS modeling convention, in-waveguide amplitude attenuation is neglected, and the feed-to-PA propagation is modeled through the guided phase delay. {\color{black}The transmit power is assumed to be equally distributed among the PAs on each waveguide.} {\color{black}These assumptions} allow the analysis to focus on the effects of PA placement on free-space path loss, phase alignment, and sensing accuracy~\cite{25_TCOM_DingPoor_FAS_PinchingAntennaPerspective,26_COMST_GeneralizedPASS}. As the signal propagates within transmit waveguide $m$ from the feed point {\color{black}at} $x_{\mathrm{T},m,0}$ to the $n$-th PA at position $x_{\mathrm{T},m,n}$, it accumulates a phase shift governed by the guided wavelength $\lambda_{g,\mathrm{T}} = \lambda/n_{\mathrm{eff}}$, where $n_{\mathrm{eff}}$ is the effective refractive index of the dielectric waveguide and $\lambda$ is the free{\color{black}-}space wavelength. Since the transmitted symbols are generated at the BS, their realizations are available to the sensing processor. The {transmit beamformer} for waveguide $m$ is determined by the PA positions as
\begin{multline}
	\mathbf{v}_{\mathrm{T},m}(\mathbf{x}_{\mathrm{T},m})
	=
	\bigl[
	\exp\{-j \beta_{g,\mathrm T} (x_{\mathrm{T},m,1} - x_{\mathrm{T},m,0})\},
	\ldots,\\
	\exp\{-j\beta_{g,\mathrm T} (x_{\mathrm{T},m,N_{\mathrm{T}}} - x_{\mathrm{T},m,0})\}
	\bigr]\trans / \sqrt{N_{\mathrm{T}}},
	\label{eq:tx_guided_phase_vector}
\end{multline}
where \(\beta_{g,\mathrm T} \triangleq 2\pi/\lambda_{g,\mathrm{T}}\) is the guided wavenumber of the transmit waveguides, and {\color{black}the transmit beamformer in}~\eqref{eq:tx_guided_phase_vector} satisfies \(\norm{\mathbf{v}_{\mathrm{T},m}(\mathbf{x}_{\mathrm{T},m})} = 1\).

Using the spherical{\color{black}-}wave line-of-sight (LoS) {\color{black}channel} model, define the propagation distance from the $n$-th PA on transmit waveguide $m$ to user $i$ as ${d_{\mathrm{TU},m,n,i}} \triangleq \norm{\mathbf{r}_{\mathrm{U},i} - \mathbf{r}_{\mathrm{T},m,n}}$. Defining $\beta \triangleq 2\pi/\lambda$ as the free-space wavenumber, the corresponding channel vector \(\mathbf{h}_{\mathrm{TU},m,i}(\mathbf{x}_{\mathrm{T},m}) \in \mathbb{C}^{N_{\mathrm{T}} \times 1}\) is specified element-wise as
\begin{equation}
	\!\![\mathbf{h}_{\mathrm{TU},m,i}(\mathbf{x}_{\mathrm{T},m})]_n
	=
	\frac{\sqrt{\eta} \exp\{-j \beta {d_{\mathrm{TU},m,n,i}}\}}{{d_{\mathrm{TU},m,n,i}}}
	\,
	\forall\,n \in \mathcal{N}_{\mathrm{T}}.
	\label{eq:tu_channel}
\end{equation}
Here, $\eta = \lambda^2/(16\pi^2)$ is the unit{\color{black}-}distance free-space channel power gain. Similarly, we define the propagation distance from the $n$-th PA on transmit waveguide $m$ to the target as $d_{\mathrm{TS},m,n}(\boldsymbol{\xi}) \triangleq \norm{\mathbf{r}_{\mathrm{S}}(\boldsymbol{\xi}) - \mathbf{r}_{\mathrm{T},m,n}}$, where $\mathbf{r}_{\mathrm{S}}{\color{black}(\boldsymbol{\xi})} = [x_{\mathrm{S}}, y_{\mathrm{S}}, 0]\trans$. The channel from the PAs on transmit waveguide $m$ to the target, denoted by \(\mathbf{h}_{\mathrm{TS},m}(\boldsymbol{\xi}, \mathbf{x}_{\mathrm{T},m}) \in \mathbb{C}^{N_{\mathrm{T}} \times 1}\), is given element-wise by
\begin{equation}
	\!\![\mathbf{h}_{\mathrm{TS},m}(\boldsymbol{\xi}, \mathbf{x}_{\mathrm{T},m})]_n
	\!=\!
	\frac{\sqrt{\eta} \exp\{-j\beta d_{\mathrm{TS},m,n}(\boldsymbol{\xi})\}}{d_{\mathrm{TS},m,n}(\boldsymbol{\xi})}
	\forall\,n \in \mathcal{N}_{\mathrm{T}}.\!\!
	\label{eq:ts_channel}
\end{equation}
Finally, define the propagation distance from the target to the $n$-th PA on receive waveguide $k$ as $d_{\mathrm{SR},k,n}(\boldsymbol{\xi}) \triangleq \norm{\mathbf{r}_{\mathrm{S}}(\boldsymbol{\xi}) - \mathbf{r}_{\mathrm{R},k,n}}$. The free-space channel from the target to the PAs on the $k$-th receive waveguide, denoted by \(\mathbf{h}_{\mathrm{SR},k}(\boldsymbol{\xi}, \mathbf{x}_{\mathrm{R},k}) \in \mathbb{C}^{N_{\mathrm{R}} \times 1}\), is specified element-wise as
\begin{equation}
	\!\!\!\left[\mathbf{h}_{\mathrm{SR},k}(\boldsymbol{\xi}, \mathbf{x}_{\mathrm{R},k})\right]_n
	=
	\frac{\sqrt{\eta} \exp\{-j \beta d_{\mathrm{SR},k,n}(\boldsymbol{\xi})\}}{d_{\mathrm{SR},k,n}(\boldsymbol{\xi})}
	\,
	\forall\,n \in \mathcal{N}_{\mathrm{R}}.\!
	\label{eq:sr_channel}
\end{equation}
The receive{\color{black}-}side in-waveguide propagation and the resulting scalar feed{\color{black}-}point response {will be defined in the sensing model}.

\subsection{Communication Model}
\label{subsec:communication_model}

Under WDMA, each transmit waveguide carries an independent data stream. {\color{black}Since the signal transmitted by each waveguide is received by all users, the transmissions from the other waveguides constitute multiuser interference at each user.} The signal received by communication user $i$ at {\color{black}symbol period} $\ell$ is given by
\begin{multline}
	y_{\mathrm{U},i}[\ell]
	=
	\sum \nolimits_{m \in \mathcal{M}_{\mathrm{T}}}
	\sqrt{p_m}
	\mathbf{h}_{\mathrm{TU},m,i}\trans(\mathbf{x}_{\mathrm{T},m}) \\
	\times \mathbf{v}_{\mathrm{T},m}(\mathbf{x}_{\mathrm{T},m})
	s_m[\ell]
	+
	n_{\mathrm{U},i}[\ell],
	\label{eq:communication_received_signal}
\end{multline}
where \(n_{\mathrm{U},i}[\ell] \sim \mathcal{CN}(0, \sigma_{\mathrm{U}}^2)\) is the additive white Gaussian noise (AWGN) at user $i$. Each user performs single{\color{black}-}user decoding and treats the inter-user interference as noise. {\color{black}Let $\mathbf p \triangleq [p_1, p_2, \ldots, p_{M_{\mathrm{T}}}]\trans$ denote the power allocation vector.} The SINR at communication user $i$ is given by
\begin{multline}
	\!\!\!\! \Gamma_{\mathrm{U},i} {\color{black}(\mathbf p, \mathbf X_{\mathrm T})}
	\!=\!
	p_i \left| \mathbf{h}_{\mathrm{TU},i,i}\trans(\mathbf{x}_{\mathrm{T},i}) \mathbf{v}_{\mathrm{T},i}(\mathbf{x}_{\mathrm{T},i}) \right|^2
	\Bigl[ \sum \nolimits_{m \in \mathcal{M}_{\mathrm{T}} \setminus \{i\}} \\
	p_m  \bigl| \mathbf{h}_{\mathrm{TU},m,i}\trans(\mathbf{x}_{\mathrm{T},m}) \mathbf{v}_{\mathrm{T},m}(\mathbf{x}_{\mathrm{T},m}) \bigr|^2 + \sigma_{\mathrm{U}}^2 \Bigr]^{-1}.
	\label{eq:communication_sinr}
\end{multline}
The corresponding achievable rate is $R_i {\color{black}(\mathbf p, \mathbf X_{\mathrm T})} = \log_2(1 + \Gamma_{\mathrm{U},i} {\color{black}(\mathbf p, \mathbf X_{\mathrm T})})$ {\color{black}bps/Hz}.

\subsection{Sensing Model}
\label{subsec:sensing_model}

The echo components coupled by the receive PAs on waveguide $k$ propagate through the common waveguide {\color{black}to its feed point}. Under the ideal equal{\color{black}-amplitude} and phase{\color{black}-}only model, the receive guided phase vector is
\begin{multline}
	\mathbf{v}_{\mathrm{R},k}(\mathbf{x}_{\mathrm{R},k})
	=
	\bigl[
	\exp\{-j \beta_{g, \mathrm R} (x_{\mathrm{R},k,1} - x_{\mathrm{R},k,0})\},
	\ldots,\\
	\exp\{-j \beta_{g, \mathrm R} (x_{\mathrm{R},k,N_{\mathrm{R}}} - x_{\mathrm{R},k,0})\}
	\bigr]\trans / \sqrt{N_{\mathrm{R}}},
	\label{eq:rx_guided_phase_vector}
\end{multline}
where $\lambda_{g,\mathrm{R}}$ is the receive guided wavelength and $\beta_{g, \mathrm R} \triangleq 2\pi/\lambda_{g,\mathrm{R}}$ is the receive guided wavenumber. The vector is normalized such that $\norm{\mathbf{v}_{\mathrm{R},k}(\mathbf{x}_{\mathrm{R},k})} = 1$. As on the transmit side, {\color{black}in-waveguide amplitude attenuation is neglected}. {\color{black}In addition,} intra-waveguide re-radiation, mutual coupling, and position{\color{black}-}dependent coupling losses are neglected. The resulting effective channel from the target to the feed point of receive waveguide $k$ is
\begin{equation}
	b_k(\boldsymbol{\xi}, \mathbf{x}_{\mathrm{R},k})
	\triangleq
	\mathbf{v}_{\mathrm{R},k}\trans(\mathbf{x}_{\mathrm{R},k})
	\mathbf{h}_{\mathrm{SR},k}(\boldsymbol{\xi}, \mathbf{x}_{\mathrm{R},k})
	\in \mathbb{C}.
	\label{eq:rx_feed_response}
\end{equation}
Here, the {\color{black}(ordinary) transpose rather than the Hermitian transpose is used to account for} the passive cascade of the free-space and guided propagation coefficients. Likewise, the effective channel from {\color{black}the feed point of} transmit waveguide $m$ to the target is
\begin{equation}
	a_m(\boldsymbol{\xi}, \mathbf{x}_{\mathrm{T},m})
	\triangleq
	\mathbf{h}_{\mathrm{TS},m}\trans(\boldsymbol{\xi}, \mathbf{x}_{\mathrm{T},m})
	\mathbf{v}_{\mathrm{T},m}(\mathbf{x}_{\mathrm{T},m})
	\in \mathbb{C}.
	\label{eq:tx_illumination_coefficient}
\end{equation}
Therefore, the aggregate signal illuminating the target during symbol period $\ell$ is
\begin{equation}
	\zeta[\ell]
	\triangleq
	\sum \nolimits_{m \in \mathcal{M}_{\mathrm{T}}}
	\sqrt{p_m}\,
	a_m(\boldsymbol{\xi}, \mathbf{x}_{\mathrm{T},m})
	s_m[\ell].
	\label{eq:target_illumination_signal}
\end{equation}

Collecting the target-to-feed responses across the receive waveguides gives
\begin{equation}
	\mathbf{b}(\boldsymbol{\xi}, \mathbf{X}_{\mathrm{R}})
	\triangleq
	\left[
	b_1(\boldsymbol{\xi}, \mathbf{x}_{\mathrm{R},1}),
	\ldots,
	b_{M_{\mathrm{R}}}(\boldsymbol{\xi}, \mathbf{x}_{\mathrm{R},M_{\mathrm{R}}})
	\right]\trans
	\in \mathbb{C}^{M_{\mathrm{R}} \times 1}.
	\label{eq:rx_feed_response_vector}
\end{equation}
We assume that coarse delay synchronization, direct transmit--receive leakage suppression, and clutter suppression have been performed. The sensing observation during symbol period $\ell \in \mathcal{L}$ is then
\begin{align}
	& \mathbf{y}[\ell]
	=
	\alpha
	\mathbf{b}(\boldsymbol{\xi}, \mathbf{X}_{\mathrm{R}})
	\zeta[\ell]
	+
	\mathbf{n}[\ell]
	\notag\\
	= & \,
	\alpha
	\mathbf{b}(\boldsymbol{\xi}, \mathbf{X}_{\mathrm{R}})
	\sum \nolimits_{m \in \mathcal{M}_{\mathrm{T}}}
	\sqrt{p_m}\,
	a_m(\boldsymbol{\xi}, \mathbf{x}_{\mathrm{T},m})
	s_m[\ell]
	+
	\mathbf{n}[\ell], \!\!
	\label{eq:sensing_snapshot}
\end{align}
where $\mathbf{y}[\ell] \in \mathbb{C}^{M_{\mathrm{R}} \times 1}$ contains the signals observed at the $M_{\mathrm{R}}$ {receive waveguide feed points} and \(\mathbf{n}[\ell] \sim \mathcal{CN} \left(\mathbf{0}, \sigma_{\mathrm{R}}^2\mathbf{I}_{M_{\mathrm{R}}} \right)\) is the AWGN at {the receive waveguide feed points.} The noise vectors are independent across symbol periods and independent of the transmitted symbols. The complex target reflection coefficient $\alpha$\footnote{{{\color{black}One can estimate $\alpha$} from previously received sensing echoes through coherent signal processing{\color{black}. The coefficient} is assumed to remain {\color{black}constant} over the considered sensing interval.} {\color{black}We neglect any estimation error in $\alpha$.}}, including its phase, is assumed to be known.

Define the transmitted symbol matrix as
\begin{equation}
	\mathbf{S}
	\triangleq
	[\mathbf{s}[1], \mathbf{s}[2], \ldots, \mathbf{s}[L]]
	\in \mathbb{C}^{M_{\mathrm{T}} \times L},
	\label{eq:communication_symbol_matrix}
\end{equation}
whose $m$-th row is $\mathbf{s}_m \triangleq [s_m[1], s_m[2], \ldots, s_m[L]] \in \mathbb{C}^{1 \times L}$. Stacking the sensing observations over the $L$ symbol periods yields
\begin{equation}
	\mathbf{Y}
	=
	\alpha
	\mathbf{b}(\boldsymbol{\xi}, \mathbf{X}_{\mathrm{R}})
	\sum \nolimits_{m \in \mathcal{M}_{\mathrm{T}}}
	\sqrt{p_m}\,
	a_m(\boldsymbol{\xi}, \mathbf{x}_{\mathrm{T},m})
	\mathbf{s}_m
	+
	\mathbf{N},
	\label{eq:sensing_observation_matrix}
\end{equation}
where $\mathbf{Y} \triangleq [\mathbf{y}[1], \mathbf{y}[2], \ldots, \mathbf{y}[L]] \in \mathbb{C}^{M_{\mathrm{R}} \times L}$ and $\mathbf{N} \triangleq [\mathbf{n}[1], \mathbf{n}[2], \ldots, \mathbf{n}[L]]$.

\subsection{Cram\'er--Rao Bound for Target Localization}
\label{subsec:crb}

We derive the CRB for estimating the target-coordinate vector $\boldsymbol{\xi}$ from the sensing observation in~\eqref{eq:sensing_snapshot} following standard estimation-theoretic analysis~\cite{kay1993fundamentals} and the PASS-assisted ISAC formulation in~\cite{11587346}. Conditioned on the transmitted symbol matrix $\mathbf{S}$, the observations are independent across symbol periods and satisfy
\begin{equation}
	\mathbf{y}[\ell] \mid \mathbf{S}
	\sim
	\mathcal{CN}\left(
	\boldsymbol{\mu}[\ell],
	\sigma_{\mathrm{R}}^2\mathbf{I}_{M_{\mathrm{R}}}
	\right),
	\,
	\forall\,\ell \in \mathcal{L},
	\label{eq:conditional_observation_distribution}
\end{equation}
where $\boldsymbol{\mu}[\ell] \in \mathbb{C}^{M_{\mathrm{R}} \times 1}$ denotes the conditional mean and is given by
\begin{equation}
	\boldsymbol{\mu}[\ell]
	=
	\alpha
	\mathbf{b}(\boldsymbol{\xi}, \mathbf{X}_{\mathrm{R}})
	\sum \nolimits_{m \in \mathcal{M}_{\mathrm{T}}}
	\sqrt{p_m}\,
	a_m(\boldsymbol{\xi}, \mathbf{x}_{\mathrm{T},m})
	s_m[\ell].
	\label{eq:sensing_conditional_mean}
\end{equation}

For transmit waveguide $m$, define the Jacobian of its cascaded sensing response as
\begin{multline}
	\!\!\!\! \mathbf{D}_m(\boldsymbol{\xi}, {\color{black} \mathbf X_{\mathrm T}, \mathbf X_{\mathrm R}})
	\triangleq
	\frac{\partial[
		a_m(\boldsymbol{\xi}, \mathbf{x}_{\mathrm{T},m})
		\mathbf{b}(\boldsymbol{\xi}, \mathbf{X}_{\mathrm{R}})]}
	{\partial\boldsymbol{\xi}\trans}
	\!=\!
	a_m(\boldsymbol{\xi}, \mathbf{x}_{\mathrm{T},m})
	\\
	\times \frac{\partial\mathbf{b}(\boldsymbol{\xi}, \mathbf{X}_{\mathrm{R}})}
	{\partial\boldsymbol{\xi}\trans}
	+
	\mathbf{b}(\boldsymbol{\xi}, \mathbf{X}_{\mathrm{R}})
	\frac{\partial a_m(\boldsymbol{\xi}, \mathbf{x}_{\mathrm{T},m})}
	{\partial\boldsymbol{\xi}\trans}
	\in \mathbb{C}^{M_{\mathrm{R}} \times 2}.
	\label{eq:per_waveguide_sensing_jacobian}
\end{multline}
The two terms {\color{black}on the right-hand side} capture the target-position sensitivities of the receive and transmit responses, respectively. 

The aggregate sensing-response Jacobian during symbol period $\ell$ is {\color{black}given by}
\begin{equation}
	\mathbf{G}[\ell]
	\triangleq
	\sum \nolimits_{m \in \mathcal{M}_{\mathrm{T}}}
	\sqrt{p_m}\,
	s_m[\ell]
	\mathbf{D}_m(\boldsymbol{\xi}, {\color{black}\mathbf X_{\mathrm T}, \mathbf X_{\mathrm R}})
	\in \mathbb{C}^{M_{\mathrm{R}} \times 2},
	\label{eq:aggregate_sensing_jacobian}
\end{equation}
such that \(\partial\boldsymbol{\mu}[\ell] / 
\partial\boldsymbol{\xi}\trans = \alpha\mathbf{G}[\ell]\).
Since the noise covariance in~\eqref{eq:conditional_observation_distribution} is independent of $\boldsymbol{\xi}$, the Slepian--Bangs formula~\cite{vantrees2002optimum} yields the conditional FIM
\begin{equation}
	\mathbf{J}(\boldsymbol{\xi}, {\color{black}\mathbf X_{\mathrm T}, \mathbf X_{\mathrm R}}{\color{black}, \mathbf p} \mid \mathbf{S})
	=
	\frac{2|\alpha|^2}{\sigma_{\mathrm{R}}^2}
	\sum \nolimits_{\ell \in \mathcal{L}}
	\Re\left\{
	\mathbf{G}\herm[\ell]
	\mathbf{G}[\ell]
	\right\}
	\in \mathbb{R}^{2 \times 2}.
	\label{eq:conditional_fim}
\end{equation}

Since $\mathbf{S}$ is known to the sensing processor and its distribution is independent of $\boldsymbol{\xi}$, the FIM associated with the observation pair $(\mathbf{Y}, \mathbf{S})$ is obtained by averaging~\eqref{eq:conditional_fim} over $\mathbf{S}$. Using the independent unit-variance signaling assumption, $\mathbb{E}\{s_m^{*}[\ell]s_{m'}[\ell]\} = \delta_{mm'}$, where $\delta_{mm'}$ denotes the Kronecker delta. {Hence, the symbol-averaged FIM is}
{\begin{align}
		& \overline{\mathbf{J}}(\boldsymbol{\xi}, {\color{black}\mathbf X_{\mathrm T}, \mathbf X_{\mathrm R}}, \mathbf{p})
		\triangleq   
		\mathbb{E}_{\mathbf{S}}
		\left\{
		\mathbf{J}(\boldsymbol{\xi}, {\color{black}\mathbf X_{\mathrm T}, \mathbf X_{\mathrm R}}{\color{black}, \mathbf p} \mid \mathbf{S})
		\right\} \notag \\
		= & \ 
		\sum\nolimits_{m \in \mathcal{M}_{\mathrm{T}}}
		p_m\mathbf{Q}_m(\boldsymbol{\xi}, {\color{black}\mathbf X_{\mathrm T}, \mathbf X_{\mathrm R}}),
		\label{eq:average_fim}
	\end{align}
	where {\color{black}for a given $m \in \mathcal M_{\mathrm T}$}
	\begin{align}
		& \mathbf{Q}_m(\boldsymbol{\xi},  {\color{black}\mathbf X_{\mathrm T}, \mathbf X_{\mathrm R}}) \notag \\
		\triangleq & 
		\frac{2L|\alpha|^2}{\sigma_{\mathrm{R}}^2}
		\Re\left\{
		\mathbf{D}_m\herm(\boldsymbol{\xi}, {\color{black}\mathbf X_{\mathrm T}, \mathbf X_{\mathrm R}})
		\mathbf{D}_m(\boldsymbol{\xi}, {\color{black}\mathbf X_{\mathrm T}, \mathbf X_{\mathrm R}})
		\right\}
		\in \mathbb{S}_+^2,
		\label{eq:per_waveguide_fim_matrix}
\end{align}}%
and $\mathbb{S}_+^2$ denotes the cone of $2 \times 2$ real symmetric positive-semidefinite matrices. The matrix $\mathbf{Q}_m(\boldsymbol{\xi}, {\color{black}\mathbf X_{\mathrm T}, \mathbf X_{\mathrm R}})$ represents the FIM contribution {\color{black}of waveguide $m$} per unit transmit power. For fixed $\mathbf{X}_{\mathrm{T}}$ and $\mathbf{X}_{\mathrm{R}}$, the symbol-averaged FIM in~\eqref{eq:average_fim} is affine in the transmit power vector $\mathbf{p}$. Here, $L$ accounts for information accumulation over the coherent sensing interval.

Under the standard regularity conditions~\cite{kay1993fundamentals}, any {\color{black}unbiased} estimator $\hat{\boldsymbol{\xi}}(\mathbf{Y}, \mathbf{S})$ satisfying \(\mathbb{E}_{\mathbf{S},\mathbf{N}} \bigl\{ \hat{\boldsymbol{\xi}}(\mathbf{Y}, \mathbf{S}) \bigr\} = \boldsymbol{\xi} \) obeys \(\mathbb{E}_{\mathbf{S},\mathbf{N}} \bigl\{(\hat{\boldsymbol{\xi}} - \boldsymbol{\xi}) (\hat{\boldsymbol{\xi}} - \boldsymbol{\xi})\trans \bigr\} \succeq \overline{\mathbf{J}}^{-1}(\boldsymbol{\xi}, {\color{black}\mathbf X_{\mathrm T}, \mathbf X_{\mathrm R}, \mathbf p})\), provided that $\overline{\mathbf{J}}(\boldsymbol{\xi}, {\color{black}\mathbf X_{\mathrm T}, \mathbf X_{\mathrm R}, \mathbf p}) \succ \mathbf{0}$. The scalar CRB, corresponding to the {\color{black}lower bound on the mean squared position error}, is then defined as
\begin{equation}
	\mathsf{CRB}(\boldsymbol{\xi}, {\color{black}\mathbf X_{\mathrm T}, \mathbf X_{\mathrm R}, \mathbf p}) \triangleq \tr\Bigl( \overline{\mathbf{J}}^{-1}(\boldsymbol{\xi}, {\color{black}\mathbf X_{\mathrm T}, \mathbf X_{\mathrm R}, \mathbf p}) \Bigr), \label{eq:scalar_crb}
\end{equation}
and therefore
\begin{equation}
	\mathbb{E}_{\mathbf{S},\mathbf{N}} \Bigl\{ \bigl\|\hat{\boldsymbol{\xi}} - \boldsymbol{\xi}\bigr\|^2 \Bigr\} \geq \mathsf{CRB}(\boldsymbol{\xi}, {\color{black}\mathbf X_{\mathrm T}, \mathbf X_{\mathrm R}, \mathbf p}). \label{eq:scalar_crb_interpretation}
\end{equation}
The resulting CRB {\color{black}provides} {\color{black}a lower bound on the mean squared localization error} averaged over the random communication symbols {\color{black}and receiver noise}.

\section{Problem Formulation}
\label{sec:problem_formulation}

We formulate an optimization problem for the joint design of the transmit PA position matrix $\mathbf X_{\mathrm T}$, the receive PA position matrix $\mathbf X_{\mathrm R}$, and the power allocation vector $\mathbf p$. The objective is to maximize the minimum achievable user rate subject to the {\color{black}CRB}, transmit power, and PA deployment constraints. Let $p_{\max} > 0$ denote the total transmit power budget, $\epsilon > 0$ the prescribed {\color{black}CRB} threshold in $\mathrm{m}^2$, {\color{black}and} $d_{\min} > 0$ the minimum spacing between adjacent PAs. {The parameter $X_{\min} > 0$ specifies the minimum separation between the feed point and the first PA on each waveguide, while $X_{\max} = L_w$ represents the physical endpoint of the waveguide.} {\color{black}Here, $L_w$ denotes the length of each transmit and receive waveguide.} {To ensure that the transmit{\color{black}-} and receive{\color{black}-}side PA position feasible sets are nonempty, the deployment interval satisfies $L_w - X_{\min} \geq (\max\{N_{\mathrm T}, N_{\mathrm R}\} - 1)d_{\min}$.} {\color{black}Throughout the optimization, the FIM is evaluated at the nominal target position $\boldsymbol{\xi}_0$, with the subscript $0$ omitted for notational simplicity.} The resulting optimization problem is formulated as follows:
\begin{subequations}
	\label{eq:P0}
	\begin{align}
		\underset{\mathbf X_{\mathrm T},\,\mathbf X_{\mathrm R},\,\mathbf p}{\maximize}
		&\quad \min \nolimits_{i \in \mathcal M_{\mathrm T}} R_i {\color{black}({\color{black}\mathbf p, }\mathbf X_{\mathrm T})}
		\label{eq:P0_objective}\\
		\st
		&\quad \tr\Bigl(\overline{\mathbf J}^{-1}(\boldsymbol{\xi}, {\color{black}\mathbf X_{\mathrm T}, \mathbf X_{\mathrm R}, \mathbf p})\Bigr) \leq \epsilon,
		\label{eq:P0_crb}\\
		&\quad \sum \nolimits_{m \in \mathcal M_{\mathrm T}} p_m \leq p_{\max},
		\label{eq:P0_power_budget}\\
		&\quad p_m \geq 0,\quad \forall\,m \in \mathcal M_{\mathrm T},
		\label{eq:P0_power_nonnegative}\\
		&\quad\mathbf{X}_{\mathrm T} \in \mathcal{F}_{\mathrm T},\label{txregion}\\
		&\quad\mathbf{X}_{\mathrm R} \in \mathcal{F}_{\mathrm R}.\label{rxregion}
	\end{align}
\end{subequations}
{where $\mathcal{F}_{\mathrm T}$ and $\mathcal{F}_{\mathrm R}$ denote the feasible PA position sets for the transmit and receive waveguides, respectively, defined in~\eqref{txfeasibleset} and~\eqref{rxfeasibleset}.}
\begin{figure*}
	{\color{black}
		\begin{equation}\label{txfeasibleset}
			\mathcal{F}_{\mathrm T} \triangleq
			\Big\{ \mathbf{X}_{\mathrm T} \in \mathbb{R}^{N_{\mathrm T} \times M_{\mathrm T}}:
			\ X_{\min} \leq x_{\mathrm T,m,1}, 
			\, x_{\mathrm T,m,N_{\mathrm T}} \leq L_w,
			\, x_{\mathrm T,m,n+1} - x_{\mathrm T,m,n} \geq d_{\min}, 
			\forall m \in \mathcal{M}_{\mathrm T}, \forall n \in \mathcal N_{\mathrm T} \setminus \{{\color{black}N_{\mathrm T}}\}
			\Big\},
		\end{equation}
		\begin{equation}\label{rxfeasibleset}
			\mathcal{F}_{\mathrm R} \triangleq
			\Big\{ \mathbf{X}_{\mathrm R} \in \mathbb{R}^{N_{\mathrm R} \times M_{\mathrm R}} :
			X_{\min} \leq x_{\mathrm R,k,1},
			\, x_{\mathrm R,k,N_{\mathrm R}} \leq L_w,
			\, x_{\mathrm R,k,n+1} - x_{\mathrm R,k,n} \geq d_{\min}, 
			\forall k \in \mathcal{M}_{\mathrm R}, \forall n \in \mathcal N_{\mathrm R} \setminus \{{\color{black}N_{\mathrm R}}\}
			\Big\}.
		\end{equation}
	}
	\hrulefill
\end{figure*}
Constraint~\eqref{eq:P0_crb} enforces the prescribed {\color{black}CRB threshold}. Since the {\color{black}symbol-averaged} FIM is \emph{positive semidefinite} by construction, the inverse in~\eqref{eq:P0_crb} {\color{black}exists} only when the FIM is \emph{positive definite}; this requirement is therefore implicit in the domain of the trace-inverse function. Constraints~\eqref{eq:P0_power_budget} and~\eqref{eq:P0_power_nonnegative} specify the feasible power allocation set. 
{Constraints~\eqref{txregion} and~\eqref{rxregion} restrict the transmit and receive PA position matrices to their respective feasible sets defined in~\eqref{txfeasibleset} and~\eqref{rxfeasibleset}. In these sets, the first condition specifies the minimum distance $X_{\min}$ between the feed point and the first PA, while the second condition ensures that the last PA does not exceed the physical waveguide length $L_w$. The remaining condition imposes a minimum spacing of $d_{\min}$ between adjacent PAs, which also ensures their successive ordering along the $x$-axis.}

Although the power allocation and PA deployment constraints define convex sets, problem~\eqref{eq:P0} is highly nonconvex. In particular, the objective is the pointwise minimum of nonconcave, interference-coupled rate functions, while the PA positions enter the desired- and interference-channel gains and the sensing FIM through {\color{black}the distance-dependent amplitudes and propagation phases}. Consequently, {\color{black}the objective is not jointly concave, and the CRB constraint is not jointly convex} in $\mathbf X_{\mathrm T}$, $\mathbf X_{\mathrm R}$, and $\mathbf p$.

\section{Proposed Solution}
\label{sec:proposed_solution}

To solve~\eqref{eq:P0}, we adopt an alternating optimization (AO) framework that iteratively updates the power allocation vector and the PA position matrices. We first derive the power allocation update for fixed $\mathbf{X}_{\mathrm{T}}$ and $\mathbf{X}_{\mathrm{R}}$.

\subsection{Power-Allocation Optimization}
\label{subsec:power_allocation}

{\color{black}We keep the PA positions $(\mathbf X_{\mathrm T}, \mathbf X_{\mathrm R})$ fixed in this subsection, and therefore, we drop the explicit dependence of different quantities on these variables throughout this {\color{black}subsection}.} {\color{black}Let $g_{m,i}$ denote} the effective channel power gain from transmit waveguide $m$ to user $i$, {\color{black}given by}
\begin{equation}
	g_{m,i}
	\triangleq
	\left|
	\mathbf{h}_{\mathrm{TU},m,i}\trans(\mathbf{x}_{\mathrm{T},m})
	\mathbf{v}_{\mathrm{T},m}(\mathbf{x}_{\mathrm{T},m})
	\right|^2,
	\,
	\forall\,m, i \in \mathcal{M}_{\mathrm{T}}.
	\label{eq:effective_communication_gain}
\end{equation}
Here, $g_{i,i}$ denotes {the power gain of the desired channel for user $i$}, whereas $g_{m,i}$, $m \neq i$, denotes {the power gain of the interference channel} from transmit waveguide $m$ to user $i$.

The power allocation subproblem is then {\color{black}given by}
\begin{equation}
	\underset{\mathbf{p}}{\maximize} \Bigl\{\min \nolimits_{i \in \mathcal{M}_{\mathrm{T}}} R_i {\color{black}(\mathbf p)} \Big| \tr\Bigl(\overline{\mathbf{J}}^{-1} \! (\boldsymbol{\xi}, \mathbf{p}) \! \Bigr) \! \leq \! \epsilon, 
	~\eqref{eq:P0_power_budget},~\eqref{eq:P0_power_nonnegative}\Bigr\}.
	\label{eq:power_allocation_subproblem}
\end{equation}
Since $\log_2(1 + x)$ is strictly increasing in $x$, maximizing the minimum achievable rate is equivalent to maximizing the minimum user SINR. Introducing a common SINR variable $\gamma \geq 0$, problem~\eqref{eq:power_allocation_subproblem} is equivalently reformulated as
\begin{subequations}
	\label{eq:power_allocation_sinr_form}
	\begin{align}
		\underset{\mathbf{p},\,\gamma}{\maximize}
		&\quad
		\gamma
		\label{eq:power_allocation_sinr_objective}\\
		\st
		&\quad
		\Gamma_{\mathrm{U},i}(\mathbf{p})
		\geq \gamma
		\, 
		\quad\forall i \in \mathcal{M}_{\mathrm{T}},
		\label{eq:power_allocation_sinr_constraints}\\
		&\quad 
		\frac{1}{\epsilon}\tr\Bigl(\overline{\mathbf{J}}^{-1}(\boldsymbol{\xi}, \mathbf{p}) \Bigr) 
		\leq 1, \label{eq:power_allocation_crb} \\
		&~\eqref{eq:P0_power_budget},~\eqref{eq:P0_power_nonnegative}.
		\notag
	\end{align}
\end{subequations}
If $\gamma^\star$ denotes the optimal value of~\eqref{eq:power_allocation_sinr_form}, the corresponding optimal worst-user rate is {\color{black}obtained as $R_{\min}^\star = \log_2(1 + \gamma^\star)$.} For any prescribed $\gamma$, constraint~\eqref{eq:power_allocation_sinr_constraints} is equivalent to
\begin{equation}
	p_i g_{i,i}
	-
	\gamma
	\sum \nolimits_{m \in \mathcal{M}_{\mathrm{T}} \setminus \{i\}}
	p_m g_{m,i}
	\geq
	\gamma\sigma_{\mathrm{U}}^2,
	\,
	\forall i \in \mathcal{M}_{\mathrm{T}}.
	\label{eq:affine_sinr_constraints}
\end{equation}
Hence, for any fixed $\gamma$, the SINR constraints define a polyhedral feasible set in $\mathbf p$.

The mapping $\mathbf{p} \mapsto \overline{\mathbf{J}}(\boldsymbol{\xi}, \mathbf{p})$ is affine, while the trace-inverse function $\tr(\mathbf{A}^{-1})$ is convex on the positive definite cone. Hence, constraint~\eqref{eq:power_allocation_crb} is convex in $\mathbf{p}$ over its natural domain, where $\overline{\mathbf{J}}(\boldsymbol{\xi}, \mathbf{p}) \succ \mathbf{0}$. Thus, for fixed $\gamma$, feasibility of~\eqref{eq:power_allocation_sinr_form} can be determined by solving
\begin{subequations}
	\label{eq:power_allocation_feasibility}
	\begin{align}
		\underset{\mathbf{p}}{\mathrm{find}}
		&\quad
		\mathbf{p}
		\label{eq:power_allocation_feasibility_objective}\\
		\st
		& \quad
		p_i g_{i,i} - \gamma 
		\sum \nolimits_{m \in \mathcal{M}_{\mathrm{T}} \setminus \{i\}} p_m g_{m,i} \notag \\
		& \hspace{3cm} \geq \gamma\sigma_{\mathrm{U}}^2, \,
		\forall i \in \mathcal{M}_{\mathrm{T}},
		\label{eq:power_allocation_feasibility_sinr}\\
		&\quad
		\frac{1}{\epsilon}\tr\Bigl[
		\Bigl(
		\sum \nolimits_{m \in \mathcal{M}_{\mathrm{T}}} p_m\mathbf{Q}_m(\boldsymbol{\xi})
		\Bigr)^{-1}
		\Bigr] \leq 1,
		\label{eq:power_allocation_feasibility_crb}\\
		&~\eqref{eq:P0_power_budget},~\eqref{eq:P0_power_nonnegative}.
		\notag
	\end{align}
\end{subequations}
Problem~\eqref{eq:power_allocation_feasibility} is a convex feasibility problem. Feasibility is monotonic with respect to $\gamma$ in the sense that, if a {target value} $\gamma$ is feasible, then any {target value} $\gamma' \in [0, \gamma]$ is also feasible. Hence, the maximum feasible common SINR can be determined globally by bisection {over the initial range} of $\gamma$, with each trial value assessed by solving the convex feasibility problem~\eqref{eq:power_allocation_feasibility}.

Before initializing the bisection procedure, problem~\eqref{eq:power_allocation_feasibility} is solved for $\gamma = 0$. If it is infeasible, the {\color{black}CRB constraint} and the transmit power constraints cannot be satisfied simultaneously for the fixed PA positions. Otherwise, a valid initial bisection interval is obtained as \(\gamma_{\mathrm{L}}^{(0)} = 0\) and \(\gamma_{\mathrm{U}}^{(0)} = (p_{\max} / \sigma_{\mathrm{U}}^2)\min \nolimits_{i \in \mathcal{M}_{\mathrm{T}}} g_{i,i}\). The upper endpoint is valid because $\Gamma_{\mathrm{U},i}{\color{black}(\mathbf p)} \leq (p_{\max} / \sigma_{\mathrm{U}}^2)g_{i,i}$ for every user $i$, as follows by discarding the non-negative interference term and using $p_i \leq p_{\max}$. The optimal common SINR $\gamma^\star$ is approximated via bisection by successively solving problem~\eqref{eq:power_allocation_feasibility} for different trial SINR targets. {\color{black}The bisection procedure terminates when the difference between the upper and lower bounds {\color{black}is no greater than} a prescribed tolerance ${\color{black}\epsilon}_{\mathrm{bisection}}$. The power allocation vector obtained from the last feasible instance of~\eqref{eq:power_allocation_feasibility} achieves a minimum user SINR within ${\color{black}\epsilon}_{\mathrm{bisection}}$ of the globally optimal value for the fixed PA positions.} The detailed procedure is summarized in Algorithm~\ref{alg:power_allocation}.

\subsection{PA Position Optimization}
\label{subsec:pa_position_optimization}

{\color{black}In this subsection, we keep the power allocation vector fixed, and therefore drop the {\color{black}explicit} dependence of different metrics on $\mathbf p$.} The transmit and receive PA positions are jointly optimized through the following reformulation of~\eqref{eq:P0}: 
\begin{subequations}
	\label{eq:position_subproblem}
	\begin{align}
		\underset{\mathbf X_{\mathrm T},\,\mathbf X_{\mathrm R}}{\maximize}
		&\quad \min \nolimits_{i \in \mathcal M_{\mathrm T}} R_i(\mathbf X_{\mathrm T})
		\label{eq:position_objective}\\
		\st
		&\quad \frac{1}{\epsilon}\tr \Bigl( \overline{\mathbf J}^{-1}(\boldsymbol\xi, \mathbf X_{\mathrm T}, \mathbf X_{\mathrm R}) \Bigr) \leq 1,
		\label{eq:position_crb}\\
		&\quad \mathbf X_{\mathrm T} \in \mathcal F_{\mathrm T},
		\label{eq:position_tx_set}\\
		&\quad \mathbf X_{\mathrm R} \in \mathcal F_{\mathrm R}.
		\label{eq:position_rx_set}
	\end{align}
\end{subequations}
Problem~\eqref{eq:position_subproblem} is non-convex because the communication rates and the sensing FIM depend non-linearly on the PA positions through the distance{\color{black}-}dependent amplitudes and propagation phases.
{\color{black}Although successive convex approximation (SCA) could be applied, constructing suitable convex surrogates for the interference-coupled communication rates and the trace-inverse CRB is challenging due to the nonlinear dependence of the channel coefficients on the PA positions.} We therefore adopt a gradient{\color{black}-}based {\color{black}PDD}~\cite{2020_TSP_PenaltyShi, 22_WCL_Kumar_PDDGP} framework that exploits the exact first-order derivatives and the {\color{black}convexity} of $\mathcal F_{\mathrm T}$ and $\mathcal F_{\mathrm R}$.

{\color{black}The} point-wise minimum in~\eqref{eq:position_objective} is continuous but generally non-smooth. We therefore employ the smooth soft-min approximation~\cite{nesterov2005smooth}
\begin{align}
	& \min \nolimits_{i \in \mathcal M_{\mathrm T}} R_i(\mathbf X_{\mathrm T}) \notag \\
	\approx & 
	-\frac{1}{\varrho}
	\ln \left(
	\sum \nolimits_{i \in \mathcal M_{\mathrm T}}
	\exp \left\{-\varrho R_i(\mathbf X_{\mathrm T})\right\}
	\right) \triangleq \widetilde R_{\varrho}(\mathbf X_{\mathrm T}),
	\label{eq:soft_min_rate}
\end{align}
where $\varrho > 0$ is the smoothing parameter.

{\color{black}To incorporate the CRB constraint~\eqref{eq:position_crb} into the augmented objective, we introduce a non-negative slack variable $\tau$ and} define $f(\mathbf X_{\mathrm T}, \mathbf X_{\mathrm R}, \tau) \triangleq \frac{1}{\epsilon} \tr \left(\overline{\mathbf J}^{-1}(\boldsymbol\xi, \mathbf X_{\mathrm T}, \mathbf X_{\mathrm R})\right) + \tau - 1$. {\color{black}Constraint~\eqref{eq:position_crb} is equivalent to the existence of $\tau \geq 0$ such that} $f(\mathbf X_{\mathrm T}, \mathbf X_{\mathrm R}, \tau) = 0$. Hence, using~\eqref{eq:position_subproblem} and~\eqref{eq:soft_min_rate}, we define the following augmented objective function:
\begin{align}
	& \mathscr F_{\nu,\rho}(\mathbf X_{\mathrm T}, \mathbf X_{\mathrm R}, \tau) \notag \\
	\triangleq &\,  
	\widetilde R_{\varrho}(\mathbf X_{\mathrm T})
	-\nu f(\mathbf X_{\mathrm T}, \mathbf X_{\mathrm R}, \tau)
	-\frac{1}{2\rho}
	f^2(\mathbf X_{\mathrm T}, \mathbf X_{\mathrm R}, \tau),
	\label{eq:position_augmented_objective}
\end{align}
where $\nu$ is the Lagrange multiplier and $\rho > 0$ is the penalty parameter.
For fixed $(\nu, \rho)$, {\color{black}we {\color{black}consider} the following augmented position sub-problem:}
\begin{equation}
	\underset{\mathbf X_{\mathrm T} \in \mathcal F_{\mathrm T},\,
		\mathbf X_{\mathrm R} \in \mathcal F_{\mathrm R},\,\tau \geq 0}{\maximize}
	\quad
	\mathscr F_{\nu,\rho}(\mathbf X_{\mathrm T}, \mathbf X_{\mathrm R}, \tau).
	\label{eq:position_pdd_subproblem}
\end{equation}
The transmit and receive PA position constraints are decoupled in~\eqref{eq:position_pdd_subproblem}; their coupling remains only through the augmented objective. The {\color{black}gradients} of~\eqref{eq:position_augmented_objective} with respect to (w.r.t.) $\mathbf X_{\mathrm T}$ and $\mathbf X_{\mathrm R}$ are respectively given by 
\begin{multline}
	\!\!\!\nabla_{\mathbf X_{\mathrm T}}\mathscr F_{\nu,\rho} (\mathbf X_{\mathrm T}, \mathbf X_{\mathrm R}, \tau)
	=
	\nabla_{\mathbf X_{\mathrm T}}\widetilde R_{\varrho} (\mathbf X_{\mathrm T}) \\
	\!\!\!-\frac{1}{\epsilon} (\nu + \rho^{-1} f(\mathbf X_{\mathrm T}, \mathbf X_{\mathrm R}, \tau))
	\nabla_{\mathbf X_{\mathrm T}}\tr \Bigl(\overline{\mathbf J}^{-1}(\boldsymbol\xi, \mathbf X_{\mathrm T}, \mathbf X_{\mathrm R})\Bigr), \!\!\!\!
	\label{eq:tx_augmented_gradient}
\end{multline}
and
\begin{multline}
	\nabla_{\mathbf X_{\mathrm R}}\mathscr F_{\nu,\rho} (\mathbf X_{\mathrm T}, \mathbf X_{\mathrm R}, \tau) =
	-\frac{1}{\epsilon} (\nu + \rho^{-1} f(\mathbf X_{\mathrm T}, \mathbf X_{\mathrm R}, \tau)) \\
	\times 
	\nabla_{\mathbf X_{\mathrm R}}\tr \Bigl(\overline{\mathbf J}^{-1}(\boldsymbol\xi, \mathbf X_{\mathrm T}, \mathbf X_{\mathrm R})\Bigr).
	\label{eq:rx_augmented_gradient}
\end{multline}
Note that $\bigl[\nabla_{\mathbf X_{\mathrm T}} \widetilde R_{\varrho}(\mathbf X_{\mathrm T}) \bigr]_{n,m} \triangleq \partial\widetilde R_{\varrho}(\mathbf X_{\mathrm T}) / \partial x_{\mathrm T,m,n} \, \forall\,m \in \mathcal M_{\mathrm T}, \forall\,n \in \mathcal N_{\mathrm T}$. 
{\color{black}The partial derivative of the soft-min approximation is given by}
$\partial\widetilde R_{\varrho} (\mathbf X_{\mathrm T}) / \partial x_{\mathrm T,m,n} = \sum_{i \in \mathcal M_{\mathrm T}} \omega_i \partial R_i (\mathbf X_{\mathrm T}) / \partial x_{\mathrm T,m,n}$, 
where
$\omega_i \triangleq \exp(-\varrho R_i (\mathbf X_{\mathrm T})) / \big(\sum_{j \in \mathcal M_{\mathrm T}}\exp(-\varrho R_j (\mathbf X_{\mathrm T}))\big)$. 
For each user $i$, we {\color{black}have}
\begin{equation}
	\frac{\partial R_i (\mathbf X_{\mathrm T})}{\partial x_{\mathrm T,m,n}}
	=
	\frac{1}{\ln(2)(1 + \Gamma_{\mathrm U,i}{\color{black}(\mathbf X_{\mathrm T})})}
	\frac{\partial\Gamma_{\mathrm U,i}{\color{black}(\mathbf X_{\mathrm T})}}
	{\partial x_{\mathrm T,m,n}}.
	\label{eq:rate_position_derivative}
\end{equation}
For notational convenience, the interference-plus-noise power at user $i$ is {\color{black}denoted by}
$I_i \triangleq \sum_{r \in \mathcal M_{\mathrm T} \setminus \{i\}} p_r g_{r,i} + \sigma_{\mathrm U}^2$. 
Then
\begin{equation}
	\frac{\partial\Gamma_{\mathrm U,i}{\color{black}(\mathbf X_{\mathrm T})}}
	{\partial x_{\mathrm T,m,n}}
	=
	\begin{cases}
		\displaystyle
		\frac{p_i}{I_i}
		\frac{\partial g_{i,i}}{\partial x_{\mathrm T,i,n}},
		& m = i,\\[8pt]
		\displaystyle
		-\frac{p_i g_{i,i}p_m}{I_i^2}
		\frac{\partial g_{m,i}}{\partial x_{\mathrm T,m,n}},
		& m \neq i.
	\end{cases}
	\label{eq:sinr_position_derivative}
\end{equation}
Let
$u_{m,i} \triangleq \mathbf h_{\mathrm{TU},m,i}\trans(\mathbf x_{\mathrm T,m}) \mathbf v_{\mathrm T,m}(\mathbf x_{\mathrm T,m})$, {\color{black}such that} $g_{m,i} = |u_{m,i}|^2$.
The derivative of the effective channel {\color{black}power} gain is then given by 
\begin{equation}
	\partial g_{m,i} / \partial x_{\mathrm T,m,n}
	=
	2\Re\left\{
	u_{m,i}^{*}
	\partial u_{m,i} / \partial x_{\mathrm T,m,n}
	\right\},
	\label{eq:communication_gain_derivative}
\end{equation}
where $\partial u_{m,i} / \partial x_{\mathrm T,m,n}$ is {\color{black}given by~\eqref{eq:communication_coefficient_derivative} in} Appendix~\ref{app:position_gradients}.

{\color{black}Similarly, for any scalar PA position variable $\theta \in \{x_{\mathrm T,m,n} {\color{black}:} m \in \mathcal M_{\mathrm T}, n \in \mathcal N_{\mathrm T}{\color{black}\} \cup \{x_{\mathrm R,k,q}:} k \in \mathcal M_{\mathrm R}, q \in \mathcal N_{\mathrm R}\}$,}
\begin{multline}
	\frac{\partial}{\partial\theta}
	\tr \Bigl(\overline{\mathbf J}^{-1} {\color{black}(\bm \xi, \mathbf X_{\mathrm T}, \mathbf X_{\mathrm R})}\Bigr) \\
	=
	-\tr \Bigl(
	\overline{\mathbf J}^{-1} {\color{black}(\bm \xi, \mathbf X_{\mathrm T}, \mathbf X_{\mathrm R})}
	\frac{\partial\overline{\mathbf J} {\color{black}(\bm \xi, \mathbf X_{\mathrm T}, \mathbf X_{\mathrm R})} }{\partial\theta}
	\overline{\mathbf J}^{-1} {\color{black}(\bm \xi, \mathbf X_{\mathrm T}, \mathbf X_{\mathrm R})}
	\Bigr),
	\label{eq:crb_position_derivative}
\end{multline}
where the FIM derivative $\frac{\partial\overline{\mathbf J}{\color{black}(\bm \xi, \mathbf X_{\mathrm T}, \mathbf X_{\mathrm R})}}{\partial\theta}$ is {\color{black}given by~\eqref{eq:fim_position_derivative} in} Appendix~\ref{app:position_gradients}.

Let $\Pi_{\mathcal F_{\mathrm T}}$ and $\Pi_{\mathcal F_{\mathrm R}}$ denote the Euclidean projections onto $\mathcal F_{\mathrm T}$ and $\mathcal F_{\mathrm R}$, respectively. For fixed $(\nu, \rho)$ and given {\color{black}$(\mathbf X_{\mathrm T}^{(r)}, \mathbf X_{\mathrm R}^{(r)}, \tau^{(r)})$}, the inner alternating gradient projection updates are
\begin{equation}
	\!\! \mathbf X_{\mathrm T}^{(r+1)}
	\!=
	\Pi_{\mathcal F_{\mathrm T}}
	\Bigl(
	\mathbf X_{\mathrm T}^{(r)}
	+\mu_{\mathrm T}
	\nabla_{\mathbf X_{\mathrm T}}
	\mathscr F_{\nu,\rho}
	(\mathbf X_{\mathrm T}^{(r)}, \mathbf X_{\mathrm R}^{(r)}, \tau^{(r)})
	\Bigr),\!\!
	\label{eq:pdd_tx_update}
\end{equation}
followed by
\begin{equation}
	\!\!\!\mathbf X_{\mathrm R}^{(r+1)}
	\!=\!
	\Pi_{\mathcal F_{\mathrm R}}\!
	\Bigl(
	\mathbf X_{\mathrm R}^{(r)}
	\!+\!\mu_{\mathrm R}
	\nabla_{\mathbf X_{\mathrm R}}
	\mathscr F_{\nu,\rho}
	(\mathbf X_{\mathrm T}^{(r+1)}, \mathbf X_{\mathrm R}^{(r)}, \tau^{(r)})
	\Bigr), \!\!\!
	\label{eq:pdd_rx_update}
\end{equation}
where $\mu_{\mathrm T}$ and $\mu_{\mathrm R}$ are the step sizes for the transmit and receive PA position updates, respectively. Starting from prescribed initial trial values, the step sizes are adaptively determined through backtracking line-search~\cite{Armijo1966}. {\color{black}Trial PA positions yielding a singular FIM are rejected during the line-search.} {\color{black}The projections onto $\mathcal F_{\mathrm T}$ and $\mathcal F_{\mathrm R}$ are separable across the waveguides. Specifically, for a waveguide with $N$ PAs and a trial position vector $\mathbf v\in\mathbb R^{N \times 1}$, the projection is obtained by solving
	\begin{subequations}
		\label{eq:projectionProblem}
		\begin{align}
			\!\!\!\!\!  \underset{\mathbf x \in \mathbb R^{N \times 1}}{\minimize} \,\,\,
			&\|\mathbf x-\mathbf v\|_2^2 \\
			\!\!\!\!\!  \st \,\,\,
			& x_{n+1} - x_n\geq d_{\min}, \forall\,n\in\{1,\ldots,N-1\}, \!\!\! \\
			& X_{\min}\leq x_1, \quad x_N\leq X_{\max}.
		\end{align}
	\end{subequations}
	By introducing $z_n=x_n-(n-1)d_{\min}$, this problem reduces to a bounded isotonic regression problem with the constraints $X_{\min}\leq z_1\leq\cdots\leq z_N\leq X_{\max}-(N-1)d_{\min}$. It can therefore be solved in $\mathcal O(N)$ time using the pool-adjacent-violators algorithm, rather than a generic quadratic programming solver.} After both position blocks are updated, the slack variable is updated as 
\begin{equation}
	\tau^{(r+1)}
	=
	\Bigl[
	1 - \frac{1}{\epsilon}
	\tr \Bigl(
	\overline{\mathbf J}^{-1}
	\bigl(\boldsymbol\xi, \mathbf X_{\mathrm T}^{(r+1)}, \mathbf X_{\mathrm R}^{(r+1)}\bigr)
	\Bigr) - \nu\rho
	\Bigr]^+{\color{black},}
	\label{eq:pdd_slack_update}
\end{equation}
where $[x]^+ \triangleq \max\{x, 0\}$. 
{\color{black}After the stopping criteria for the inner iterations are satisfied, the Lagrange multiplier and penalty parameter are updated as}
\begin{equation}
	\nu
	\leftarrow
	\nu + \frac{1}{\rho}
f(\mathbf X_{\mathrm T}^{(r+1)}, \mathbf X_{\mathrm R}^{(r+1)}, \tau^{(r+1)}),
	\label{eq:pdd_dual_update}
\end{equation}
and
\begin{equation}
	\rho \leftarrow \kappa\rho,
	\qquad 0 < \kappa < 1,
	\label{eq:pdd_penalty_update}
\end{equation}
respectively. 
The proposed joint PA position optimization algorithm is summarized in Algorithm~\ref{alg:position_pddagp}. {\color{black}For fixed $\nu$ and $\rho$,} the inner iterations terminate when the position and slack variable updates and the changes in the augmented objective satisfy the prescribed convergence criteria, while the outer PDD iterations {\color{black}terminate} when the {\color{black}absolute} constraint residual satisfies the required feasibility tolerance. {\color{black}Owing to the non-convexity of~\eqref{eq:position_subproblem}, global optimality is not guaranteed.}

\subsection{Overall AO Algorithm}
\label{subsec:overall_ao}

The proposed AO framework alternates between the penalty dual decomposition alternating gradient projection (PDDAGP)-based joint PA position update and the globally optimal power allocation update {\color{black}(up to the prescribed bisection tolerance)} for fixed PA positions. Algorithm~\ref{alg:position_pddagp} is applied with fixed power allocation, after which Algorithm~\ref{alg:power_allocation} updates the power allocation for the resulting PA positions. {\color{black}At each AO iteration, Algorithm~\ref{alg:position_pddagp} is initialized with the PA positions obtained in the preceding AO iteration, while the slack variable, Lagrange multiplier, penalty parameter, and trial step sizes are reinitialized to their prescribed initial values.} The procedure is repeated until {\color{black}the absolute difference between the minimum user rates obtained in two successive AO iterations {\color{black}is no greater than} a prescribed tolerance $\epsilon_{\mathrm{AO}}$}. Thus, the proposed framework jointly optimizes the PA positions and transmit power allocation to enhance the worst{\color{black}-}user communication rate while satisfying the {\color{black}CRB constraint}. {\color{black}The overall procedure is summarized in Algorithm~\ref{alg:ao}. Since the PA position subproblem is non-convex, global optimality of the overall AO solution is not guaranteed.}

\begin{algorithm}[t]
	\caption{Power Allocation for Fixed PA Positions}
	\label{alg:power_allocation}
	\KwIn{$\mathbf{X}_{\mathrm{T}}$, $\mathbf{X}_{\mathrm{R}}$,
		$p_{\max}$, and $\epsilon_{\mathrm{bisection}}$}
	\KwOut{$\mathbf p^{\star}$, $\gamma^{\star}$, $R_{\min}^{\star}$}
	
	Compute $g_{m,i}$ $\forall$ $m, i \in \mathcal M_{\mathrm T}$ and {$\mathbf Q_m(\boldsymbol\xi{\color{black}, \mathbf X_{\mathrm T}, \mathbf X_{\mathrm R}})$ $\forall$ $m \in \mathcal M_{\mathrm T}$ using the current PA positions $\mathbf{X}_{\mathrm{T}}$ and $\mathbf{X}_{\mathrm{R}}$\;}
	
	Solve~\eqref{eq:power_allocation_feasibility} for $\gamma = 0$\;
	
	\If{~\eqref{eq:power_allocation_feasibility} is infeasible}{
		\KwRet{infeasible}\;
	}
	
	Set $\gamma_{\mathrm L} \leftarrow 0$ and store the corresponding feasible power vector as $\mathbf p^{\star}$\;
	
	Set
	$\gamma_{\mathrm U}
	\leftarrow
	(p_{\max}/\sigma_{\mathrm U}^2)
	\min\nolimits_{i \in \mathcal M_{\mathrm T}} g_{i,i}$\;
	
	\Repeat{$\gamma_{\mathrm U} - \gamma_{\mathrm L}
		\leq \epsilon_{\mathrm{bisection}}$}{
		Set $\gamma \leftarrow (\gamma_{\mathrm L} + \gamma_{\mathrm U})/2$\;
		
		Solve~\eqref{eq:power_allocation_feasibility} for the trial value $\gamma$\;
		
		\eIf{~\eqref{eq:power_allocation_feasibility} is feasible}{
			Set $\gamma_{\mathrm L} \leftarrow \gamma$ and store the corresponding feasible power vector as $\mathbf p^{\star}$\;
		}{
			Set $\gamma_{\mathrm U} \leftarrow \gamma$\;
		}
	}
	
{Set $\gamma^\star \leftarrow {\color{black}\min\nolimits_{i \in \mathcal M_{\mathrm T}} \Gamma_{\mathrm U,i}(\mathbf p^\star, \mathbf X_{\mathrm T})}$\;}
	
	{Set $R_{\min}^\star \leftarrow \log_2(1 + \gamma^\star)$\;}
	
\end{algorithm}

\begin{algorithm}[t]
	\caption{Joint PA Position Optimization for Fixed {\color{black}Power Allocation}~$\mathbf p$}
	\label{alg:position_pddagp}
	\KwIn{$\mathbf X_{\mathrm T}^{(0)} \in \mathcal F_{\mathrm T}$, $\mathbf X_{\mathrm R}^{(0)} \in \mathcal F_{\mathrm R}$, $\tau^{(0)} \geq 0$, {\color{black}$\mathbf p$,} $\nu$, $\rho$, $\mu_{\mathrm T}$, $\mu_{\mathrm R}$, $0 < \kappa < 1$, {\color{black}$\epsilon_{\mathrm{inner}}$, and $\epsilon_{\mathrm{outer}}$}}
	\KwOut{$(\widehat{\mathbf X}_{\mathrm T}, \widehat{\mathbf X}_{\mathrm R})$}
	
	\Repeat{{\color{black}$|f(\mathbf X_{\mathrm T}^{(r)}, \mathbf X_{\mathrm R}^{(r)}, \tau^{(r)})| \leq \epsilon_{\mathrm{outer}}$}}{
		{\color{black}$\mathscr F^{(0)} \leftarrow \mathscr F_{\nu, \rho}\bigl( \mathbf X_{\mathrm T}^{(0)}, \mathbf X_{\mathrm R}^{(0)}, \tau^{(0)}\bigr)$\;}
		
		Set $r \leftarrow 0$\;
		
		\Repeat{{\color{black}$|\mathscr F^{({\color{black}r})} - \mathscr F^{({\color{black}r-1})}| / {\color{black}|\mathscr F^{(r-1)}|} \leq {\color{black}\epsilon}_{\mathrm{inner}}$}}{
			Obtain $\mathbf X_{\mathrm T}^{(r+1)}$ using~\eqref{eq:pdd_tx_update}\;
			
			Obtain $\mathbf X_{\mathrm R}^{(r+1)}$ using~\eqref{eq:pdd_rx_update}\;
			
			Obtain $\tau^{(r+1)}$ using~\eqref{eq:pdd_slack_update}\;
			
			{\color{black}$\mathscr F^{(r + 1)} \leftarrow \mathscr F_{\nu, \rho}\bigl( \mathbf X_{\mathrm T}^{(r+1)}, \mathbf X_{\mathrm R}^{(r+1)}, \tau^{(r + 1)}\bigr)$\;}
			
			Set $r \leftarrow r + 1$\;
		}
		
		Update $\nu$ using~\eqref{eq:pdd_dual_update} {\color{black}with $(\mathbf X_{\mathrm T}^{(r)}, \mathbf X_{\mathrm R}^{(r)}, \tau^{(r)})$}\;
		
		Update $\rho$ using~\eqref{eq:pdd_penalty_update}\;
		
		{\color{black}Set $(\mathbf X_{\mathrm T}^{(0)}, \mathbf X_{\mathrm R}^{(0)}, \tau^{(0)}) \leftarrow (\mathbf X_{\mathrm T}^{(r)}, \mathbf X_{\mathrm R}^{(r)}, \tau^{(r)})$}\;
	}
	
	Set
	$(\widehat{\mathbf X}_{\mathrm T}, \widehat{\mathbf X}_{\mathrm R})
	\leftarrow
	(\mathbf X_{\mathrm T}^{\color{black}(r)}, \mathbf X_{\mathrm R}^{\color{black}(r)})$\;
\end{algorithm}

\begin{algorithm}[t]
	\caption{Alternating Optimization Framework}
	\label{alg:ao}
	\KwIn{Initial $\mathbf X_{\mathrm T}^{(0)} \in \mathcal F_{\mathrm T}$, $\mathbf X_{\mathrm R}^{(0)} \in \mathcal F_{\mathrm R}$, $\mathbf p^{(0)}$, {\color{black}$\tau^{(0)} \geq 0$, $\nu$, $\rho$, $\mu_{\mathrm T}$, $\mu_{\mathrm R}$, $0 < \kappa < 1$, $p_{\max}$, {\color{black}$\epsilon_{\mathrm{inner}}$, $\epsilon_{\mathrm{outer}}$,} $\epsilon_{\mathrm{bisection}}$, and $\epsilon_{\mathrm{AO}}$}}
	\KwOut{$\mathbf X_{\mathrm T}^{\star}, \mathbf X_{\mathrm R}^{\star}, \mathbf p^{\star}$}
	
	{\color{black}Require $\mathbf p^{(0)}$ to satisfy~\eqref{eq:P0_power_budget} and~\eqref{eq:P0_power_nonnegative}}\;
	
	Require $\overline{\mathbf J}(\boldsymbol\xi, \mathbf X_{\mathrm T}^{(0)}, \mathbf X_{\mathrm R}^{(0)}{\color{black}, \mathbf p^{(0)}}) \succ \mathbf 0$\;
	
	Set $q \leftarrow 0$ and evaluate
	$R_{\min}^{(0)}
	=
	\min\nolimits_{i \in \mathcal M_{\mathrm T}}
	R_i({\color{black}\mathbf p^{(0)}, \mathbf X_{\mathrm T}^{(0)}})$\;
	
	\Repeat{{\color{black}$|R_{\min}^{(q)} - R_{\min}^{(q-1)}| \leq \epsilon_{\mathrm{AO}}$}}{
		Obtain $(\mathbf X_{\mathrm T}^{(q+1)}, \mathbf X_{\mathrm R}^{(q+1)})$ using Algorithm~\ref{alg:position_pddagp} for fixed $\mathbf p^{(q)}$ {\color{black}with initial PA positions $(\mathbf X_{\mathrm T}^{(0)}, \mathbf X_{\mathrm R}^{(0)}) = (\mathbf X_{\mathrm T}^{(q)}, \mathbf X_{\mathrm R}^{(q)})$}\;
		
		Obtain $\mathbf p^{(q+1)}$ using Algorithm~\ref{alg:power_allocation} for fixed {\color{black}PA positions $(\mathbf X_{\mathrm T}, \mathbf X_{\mathrm R}) = (\mathbf X_{\mathrm T}^{(q+1)}, \mathbf X_{\mathrm R}^{(q+1)})$}\;
		
		\If{Algorithm~\ref{alg:power_allocation} returns infeasible}{
			\KwRet{{\color{black}infeasible power allocation subproblem}}\;
		}
		
		Evaluate
		$R_{\min}^{(q+1)}
		=
		\min\nolimits_{i \in \mathcal M_{\mathrm T}}
		R_i({\color{black}\mathbf p^{(q+1)}, \mathbf X_{\mathrm T}^{(q+1)}})$\;
		
		Set $q \leftarrow q + 1$\;
	}
	
	Set
	$(\mathbf X_{\mathrm T}^{\star}, \mathbf X_{\mathrm R}^{\star}, \mathbf p^{\star})
	\leftarrow
	(\mathbf X_{\mathrm T}^{(q)}, \mathbf X_{\mathrm R}^{(q)}, \mathbf p^{(q)})$\;
\end{algorithm}

\subsection{Convergence Analysis}
\label{subsec:convergence}
{\color{black}Algorithm~\ref{alg:ao} successively solves the PA position and power allocation subproblems. For fixed $(\nu,\rho)$, the alternating gradient projection and exact slack variable updates in Algorithm~\ref{alg:position_pddagp} generate a non-decreasing sequence of augmented objective values, which converges owing to its boundedness. Under the regularity and asymptotic stationarity conditions established in~\cite{2020_TSP_PenaltyShi,22_WCL_Kumar_PDDGP}, the Lagrange multiplier sequence remains bounded, and hence the constraint residual approaches zero as $\rho\rightarrow0$. For the power allocation subproblem, the monotonicity of SINR feasibility and the successive halving of the bisection interval ensure convergence to the globally optimal common SINR within $\epsilon_{\mathrm{bisection}}$. Since the PA position subproblem is solved using a smooth surrogate of the original objective, minor variations in the minimum user rate may occur across successive AO iterations. Algorithm~\ref{alg:ao} therefore employs an objective-based stopping criterion, and its convergence behavior is examined numerically in Section~\ref{sec:numerical_results}.}

\subsection{Complexity Analysis}
\label{subsec:complexity}
{\color{black}The complexity of Algorithm~\ref{alg:ao} is determined by the PA position and power allocation subproblems. Exploiting the sparsity of the derivatives in Appendix~\ref{app:position_gradients}, evaluating the augmented objective and its gradients requires $\mathcal O(M_{\mathrm T}^2N_{\mathrm T}+M_{\mathrm T}M_{\mathrm R}(N_{\mathrm T}+N_{\mathrm R}))$ operations. Using the pool-adjacent-violators algorithm, the projections onto $\mathcal F_{\mathrm T}$ and $\mathcal F_{\mathrm R}$ require $\mathcal O(M_{\mathrm T}N_{\mathrm T}+M_{\mathrm R}N_{\mathrm R})$ operations and hence do not dominate the gradient evaluation. For the power allocation subproblem, each convex feasibility problem involves $M_{\mathrm T}$ power variables and a fixed-dimensional FIM, yielding a complexity of $\mathcal O(I_{\mathrm{IP}}M_{\mathrm T}^3)$ using a dense interior-point solver with $I_{\mathrm{IP}}$ Newton iterations. Thus, the overall computational complexity is
	\begin{multline}
		\mathcal O\Bigl(I_{\mathrm{AO}}\bigl[I_{\mathrm{PDD}}I_{\mathrm{inner}}I_{\mathrm{BT}}
		\bigl(M_{\mathrm T}^2N_{\mathrm T}\\
		+M_{\mathrm T}M_{\mathrm R}(N_{\mathrm T}+N_{\mathrm R})\bigr)
		+I_{\mathrm{bis}}I_{\mathrm{IP}}M_{\mathrm T}^3\bigr]\Bigr),
	\end{multline}
	where $I_{\mathrm{AO}}$, $I_{\mathrm{PDD}}$, $I_{\mathrm{inner}}$, $I_{\mathrm{BT}}$, and $I_{\mathrm{bis}}$ denote the maximum numbers of AO, outer PDD, inner PDD, backtracking, and bisection iterations, respectively. Notably, the per-iteration complexity of PA position optimization scales linearly with the numbers of transmit and receive PAs for fixed numbers of waveguides.}

\section{Numerical Results}
\label{sec:numerical_results}

{\color{black}In this section, we evaluate the performance of the proposed PA-enabled ISAC system and investigate the impact of various system parameters on the communication--sensing trade-off through numerical simulations.}

\subsection{Simulation Setup}

{\color{black}Unless otherwise specified, we consider $K = M_{\mathrm T} = M_{\mathrm R} = 2$ and $N_{\mathrm T} = N_{\mathrm R} = 3$.} The minimum separation between adjacent PAs is $d_{\min} = \lambda/2$~\cite{11424157}. The transmit and receive waveguide feed points are located at $\mathbf r_{\mathrm{T},1,0} = [0, -4, 3]\trans$~m, $\mathbf r_{\mathrm{T},2,0} = [0, 4, 3]\trans$~m, $\mathbf r_{\mathrm{R},1,0} = [0, 1.5, 3]\trans$~m, and $\mathbf r_{\mathrm{R},2,0} = [0, -1.5, 3]\trans$~m, respectively. Each waveguide has a length of $L_w = 10$~m and is deployed parallel to the $x$-axis at a height of $3$~m. {\color{black}We set} the carrier frequency $f_c = 28$~GHz, effective refractive index $n_{\mathrm{eff}} = 1.4$, $p_{\max} = 30$~dBm, $\sigma_{\mathrm{U}}^2 = \sigma_{\mathrm{R}}^2 = -80$~dBm, $\alpha = 0.1$, $\epsilon = 0.3$~m$^2$, {\color{black}and $L = 256$. For fixed transmit powers and PA positions, the CRB is inversely proportional to $L$, as follows from~\eqref{eq:average_fim}. The optimization parameters are listed in Table~\ref{tab:optimization_parameters}.}

In each Monte Carlo realization, two communication users and one sensing target are generated within the common rectangular service region $\mathcal A = [0, D_x] \times [-5, 5]$. {\color{black}The user locations are independently and uniformly generated over $\mathcal A$ and indexed such that} $y_{\mathrm{U},1} \leq y_{\mathrm{U},2}$. {\color{black}The nominal target location is uniformly generated over $\mathcal A$ subject to} $\left\|\mathbf r_\mathrm{S} - \mathbf r_{\mathrm{U},i}\right\|_2 \geq d_{\mathrm{SU},\min}$, $\forall\,i \in \{1, 2\}$, where $d_{\mathrm{SU},\min} = 0.5$~m.

The initial PA positions are selected using a minimum{\color{black}-}spacing{\color{black}-}based placement scheme. Specifically, the $N_{\mathrm{T}}$ PAs on {\color{black}the} $m$-th transmit waveguide are symmetrically centered around the associated user's $x${\color{black}-}coordinate with adjacent PAs separated by $d_{\min}$. {\color{black}To satisfy the waveguide boundary constraints, let $a_N \triangleq X_{\min} + (N - 1)d_{\min}/2$ and $b_N \triangleq X_{\max} - (N - 1)d_{\min}/2$, where $N$ denotes the number of PAs on the corresponding waveguide.} We define $\overline x_{\mathrm T,m}^{(0)} = \Pi_{[{\color{black}a_{N_{\mathrm T}}, b_{N_{\mathrm T}}}]}(x_{\mathrm U,m})$, where $\Pi_{[a,b]}(x) \triangleq \min\{\max\{x, a\}, b\}$ denotes scalar projection. The transmit PA positions are initialized as $x_{\mathrm T,m,n}^{(0)} = \overline x_{\mathrm T,m}^{(0)} + (n - (N_{\mathrm T} + 1)/2)d_{\min}$, $\forall\,m \in \mathcal M_{\mathrm T}$, $\forall\,n \in \mathcal N_{\mathrm T}$. Similarly, {\color{black}we define} $\overline x_{\mathrm R}^{(0)} = \Pi_{[{\color{black}a_{N_{\mathrm R}}, b_{N_{\mathrm R}}}]}(x_{\mathrm S})$ and {\color{black}initialize the receive PA positions as} $x_{\mathrm R,k,n}^{(0)} = \overline x_{\mathrm R}^{(0)} + (n - (N_{\mathrm R} + 1)/2)d_{\min}$, $\forall\,k \in \mathcal M_{\mathrm R}$, $\forall\,n \in \mathcal N_{\mathrm R}$.

{The {\color{black}initial power vector is obtained using} equal power} allocation, $p_m^{(0)} = p_{\max}/M_{\mathrm T}$, $\forall\,m \in \mathcal M_{\mathrm T}$. The initial PA positions need not satisfy the CRB threshold, but they must yield $\overline{\mathbf J} \succ \mathbf 0$.

\begin{table}[t]
	\centering
	\caption{Optimization Parameters}
	\label{tab:optimization_parameters}
	\begin{tabular}{lll}
		\hline
		\textbf{Symbol} & \textbf{Description} & \textbf{Value}\\
		\hline
		{\color{black}$\mu_{\mathrm T}, \mu_{\mathrm R}$} & Initial projected-gradient step size{\color{black}s} & $10^{-2}$\\
		$\varrho$ & Soft-min smoothing parameter & $10$\\
		$\rho^{(0)}$ & Initial PDD penalty parameter & $10$\\
		$\nu^{(0)}$ & Initial {\color{black}Lagrange} multiplier & $0$\\
		$\kappa$ & Penalty reduction factor & $0.1$\\
		$\beta$ & Backtracking step-size factor & $0.5$\\
		${\color{black}\epsilon_{\mathrm{bisection}}}$ & Bisection tolerance & $10^{-4}$\\
		$\epsilon_{\mathrm{AO}}$ & AO rate tolerance & $10^{-3}$\\
		${\color{black}\epsilon_{\mathrm{inner}}}$ & PDD inner-loop tolerance & $10^{-4}$\\
		${\color{black}\epsilon_{\mathrm{outer}}}$ & PDD outer-loop tolerance & $10^{-4}$\\
		\hline
	\end{tabular}
\end{table}

\begin{figure}[t]
	\centering
	\includegraphics[width=0.83\linewidth]{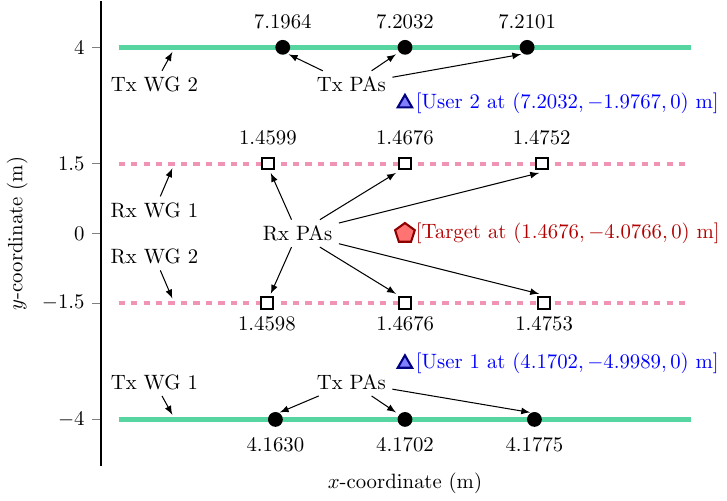}
	\caption{Optimized {\color{black}transmit and receive PA positions under joint PA positioning and power allocation.}}
	\label{fig:PA_positions}
\end{figure}
\begin{figure}
		\centering
		\includegraphics[width=0.83\linewidth]{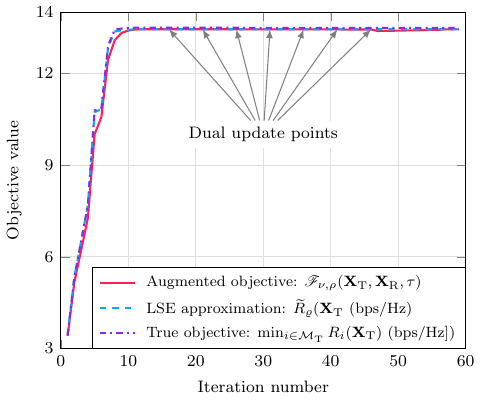}
		\caption{\color{black}Convergence of Algorithm~\ref{alg:position_pddagp}. The arrows indicate the PDD outer iterations at which the dual variable $\nu$ and the penalty parameter $\rho$ is updated.}
		\label{fig:alg2_convergence}
        \end{figure}
        \begin{figure}[t]
            \centering
		\includegraphics[width=0.83\linewidth]{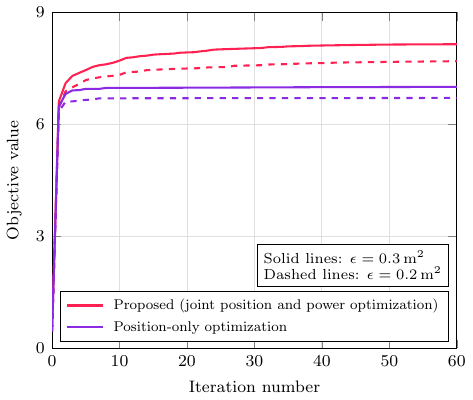}
		\caption{Average minimum user rate versus {\color{black}AO iterations for PA position optimization with and without power allocation updates}.}
		\label{fig:overallConvergence}
        \end{figure}
        \begin{figure}[!t]
            \centering
		\includegraphics[width=0.83\linewidth]{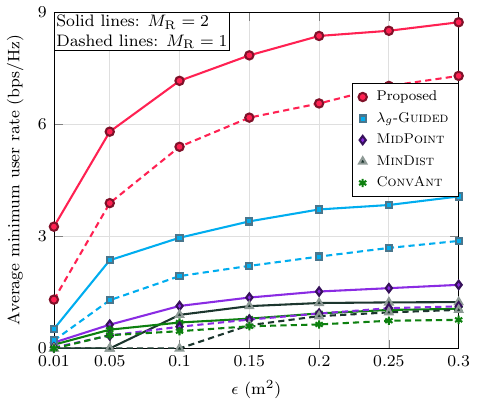}
		\caption{Average minimum user rate versus {\color{black}CRB threshold for different numbers of receive waveguides/antennas ($M_{\mathrm R}=1,2$)}.}
		\label{fig:rate_crb_final}
        \end{figure}
% Side-by-side figures
% \begin{figure*}
% 	\centering
% 	\begin{minipage}{.32\textwidth}
% 		\centering
% 		\includegraphics[width=\linewidth]{tex_results/convergencePDD.pdf}
% 		\caption{\color{black}Convergence of Algorithm~\ref{alg:position_pddagp}. The arrows indicate the PDD outer iterations at which the dual variable $\nu$ and the penalty parameter $\rho$ is updated.}
% 		\label{fig:alg2_convergence}
% 	\end{minipage}%
% 	\hfill
% 	\begin{minipage}{.32\textwidth}
% 		\centering
% 		\includegraphics[width=1\linewidth]{revised_draft_vk/tex_results/overall_convergence_}
% 		\caption{Average minimum user rate versus {\color{black}AO iterations for PA position optimization with and without power allocation updates}.}
% 		\label{fig:overallConvergence}
% 	\end{minipage}%
% 	\hfill 
% 	\begin{minipage}{.32\textwidth}
% 		\centering
% 		\includegraphics[width=\linewidth]{tex_results/Rate_vs_CRB}
% 		\caption{Average minimum user rate versus {\color{black}CRB threshold for different numbers of receive waveguides/antennas ($M_{\mathrm R}=1,2$)}.}
% 		\label{fig:rate_crb_final}
% 	\end{minipage}
% \end{figure*}

\subsection{Benchmark Schemes}
\label{baseline_schemes}

{\color{black}We compare the proposed scheme with the following benchmarks.} For all the benchmark schemes, the antenna positions are fixed, and only the transmit power allocation is optimized, subject to the total transmit power and sensing CRB constraints.

\begin{itemize}
	\item{\textbf{Minimum distance{\color{black}-}based fixed PASS} ({\color{black}\textsc{MinDist}}):}
	{The PA positions are obtained using the initialization scheme {\color{black}described in the preceding subsection} and held fixed during power allocation optimization.}
	
	\item{\textbf{Guided wavelength{\color{black}-}spaced fixed PASS} ({\color{black}\textsc{$\lambda_g$-Guided}}):} The transmit and receive PAs are {\color{black}symmetrically centered around $x_{\mathrm{U},m}$ and $x_{\mathrm S}$ with spacings $\lambda_{g,\mathrm{T}}$ and $\lambda_{g,\mathrm{R}}$, respectively~\cite{11391537}. These spacings ensure a guided phase difference of $2\pi$ between adjacent PAs, enabling approximately constructive combining when the differences in free-space propagation distances are small relative to $\lambda$.}
	
	\item{\textbf{Midpoint{\color{black}-}based fixed PASS} ({\color{black}\textsc{MidPoint}}):} The $N_{\mathrm{T}}$ transmit PAs associated with user $m$ are centered at $\bar{x}_{\mathrm{T},m} = (x_{\mathrm{U},m} + x_{\mathrm S})/2$, where {adjacent PAs are separated by $d_{\min}$.} The receive PAs are uniformly distributed along the {\color{black}feasible deployment interval of each} receive waveguide with spacing $(L_w - X_{\min})/(N_{\mathrm{R}} - 1)$. {For the \textsc{MidPoint} and \textsc{$\lambda_g$-Guided} benchmarks,} {the Tx and Rx PA group centers are projected onto their respective feasible intervals in order to satisfy the waveguide boundary constraints, ensuring that all PAs lie within the waveguide boundaries while maintaining an inter-PA spacing}.
	
	\item{\textbf{Conventional fixed-antenna system} ({\color{black}\textsc{ConvAnt}}):} Each Tx/Rx waveguide in the PASS architecture is replaced by a conventional fixed Tx/Rx antenna {at the corresponding waveguide feed point location}~\cite{11424157}.
\end{itemize}

%\begin{table}[t]
%	\centering
%	\caption{Optimized PA Positions}
%	\label{tab:optimized_positions}
%	\begin{tabular}{lcccc}
%		\hline
%		Waveguide & $y$ (m) & $x_1$ (m) & $x_2$ (m) & $x_3$ (m)\\
%		\hline
%		Tx WG 1 & $-4$ & $4.1630$ & $4.1702$ & $4.1775$\\
%		Tx WG 2 & $4$ & $7.1964$ & $7.2032$ & $7.2101$\\
%		Rx WG 1 & $1.5$ & $1.4599$ & $1.4676$ & $1.4752$\\
%		Rx WG 2 & $-1.5$ & $1.4598$ & $1.4676$ & $1.4753$\\
%		\hline
%	\end{tabular}
%\end{table}

Fig.~\ref{fig:PA_positions} shows {\color{black}a schematic representation of the optimized Tx and Rx PA positions} for the {proposed PA{\color{black}-}enabled ISAC system}. {\color{black}The vertical axis indicates the $y$-coordinates of the waveguides, while the numerical labels next to the PAs denote their optimized $x$-coordinates in meters. For clarity, the inter-PA spacings are exaggerated, and the coordinates of the users and the target are indicated separately. The Tx PAs on each waveguide are clustered around the $x$-coordinate of the corresponding user, whereas the Rx PAs are clustered around the $x$-coordinate of the target.} In particular, the optimized PA locations deviate from their initial positions by only a few millimeters. Nevertheless, because of the high sensitivity of {\color{black}the guided and free-space propagation phases to the PA positions}, these small displacements {\color{black}can substantially improve the communication and sensing performance without appreciably altering the large-scale path loss}.

\begin{figure}[!t]
	\centering
	\includegraphics[width=0.83\linewidth]{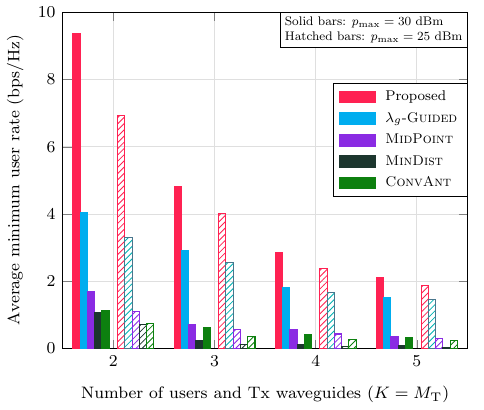}
	\caption{Average minimum user rate versus the number of {\color{black}users/Tx waveguides} ($K=M_{\mathrm T}$) for $p_{\max}=25$ and $30$~dBm.}
	\label{fig:rate_vs_users_power}
\end{figure}

\begin{figure}[!t]
	\centering
	\includegraphics[width=0.83\linewidth]{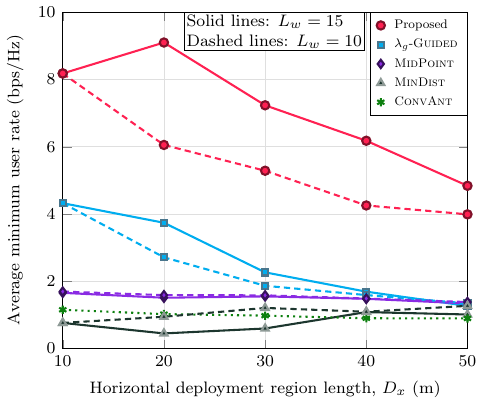}
	\caption{Average minimum user rate versus {\color{black}deployment region length} $D_x$ for waveguide lengths $L_w=10$ and $15$~m.}
	\label{fig:service_region}
\end{figure}

\begin{figure}[!t]
	\centering
	\includegraphics[width=0.83\linewidth]{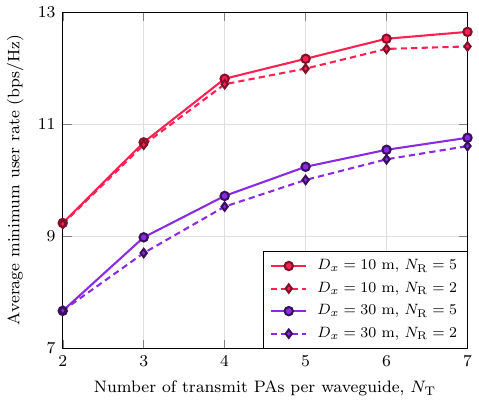}
	\caption{Average minimum user rate versus the number of Tx PAs per waveguide $N_{\mathrm T}$ for different $D_x$ and $N_{\mathrm R}$.}
	\label{fig:rate_vs_NT}
\end{figure}

{Fig.~\ref{fig:alg2_convergence} illustrates the convergence behavior of Algorithm~\ref{alg:position_pddagp} {\color{black}for a fixed power allocation}. Each point represents one complete {\color{black}inner-loop} update of \(\mathbf{X}_{\mathrm T}\), \(\mathbf{X}_{\mathrm R}\), and \(\tau\). {\color{black}The arrows indicate the outer-loop updates of the dual variable $\nu$ and the penalty parameter $\rho$.} Both the {\color{black}log-sum-exp (LSE) approximation and the actual minimum user rate} increase rapidly during the initial iterations and subsequently {\color{black}stabilize}. {\color{black}The subsequent PDD stages yield negligible rate improvements and primarily reduce the constraint residual.} The augmented objective exhibits slight variations across PDD stages due to the updates of {\color{black}$\nu$ and $\rho$}. Despite these variations, the minimum user rate remains nearly unchanged {\color{black}during the later iterations}. Finally, Algorithm~\ref{alg:position_pddagp} terminates when the {\color{black}absolute constraint residual falls below the prescribed outer-loop tolerance}.}

Fig.~\ref{fig:overallConvergence} compares the convergence behavior of the proposed joint Tx/Rx PA position and power optimization with the position-only scheme under fixed power allocation {for $\epsilon= 0.3$ and $0.2$~m$^2$, averaged over 200 Monte Carlo realizations}. {\color{black}At each iteration, both schemes update the Tx and Rx PA positions according to Line~5 of Algorithm~\ref{alg:ao}, while only the proposed scheme updates the power allocation according to Line~6. For both schemes,} the PA positions are initialized according to {\color{black}the procedure described in the simulation setup, with equal power allocation}. The initial {\color{black}average} minimum user rate is {\color{black}$0.42~\mathrm{bps/Hz}$}. After the first {\color{black}iteration of each scheme}, {for $\epsilon=0.3$~m$^2$}, the {\color{black}average} minimum user rate increases to approximately {\color{black}$6.83$ and $6.68~\mathrm{bps/Hz}$} {for the proposed and position-only schemes, respectively.} {These results indicate that PA position optimization provides the dominant performance gain by improving desired channel conditions and mitigating inter-user interference. {\color{black}Joint optimization further improves the average minimum user rate, }{achieving gains of approximately 16\% and 15\% over the position-only scheme for $\epsilon=0.3$~m$^2$ and $\epsilon=0.2$~m$^2$, respectively across the considered configurations. As expected, both schemes achieve higher rates
as $\epsilon$ increases (i.e., as the sensing constraint becomes less
restrictive).

Fig.~\ref{fig:rate_crb_final} illustrates the communication{\color{black}--}sensing trade-off for the proposed and benchmark schemes with $M_{\mathrm T}=K=2$, $D_x=10$~m, and $p_{\max}=30$~dBm, {averaged over 100 Monte Carlo realizations.} {\color{black}Relaxing the CRB threshold enlarges the feasible set of~\eqref{eq:P0}, providing greater flexibility to optimize the communication performance. The proposed PASS achieves the highest minimum user rate by exploiting Tx PA positioning for constructive signal combining and interference suppression, while Rx PA positioning improves sensing accuracy without directly affecting the communication channels. Among the fixed PASS schemes, \textsc{$\lambda_g$-Guided} performs best owing to more favorable phase alignment, whereas the inferior performance of \textsc{MinDist} demonstrates that reducing propagation distances alone is insufficient. The conventional scheme additionally lacks the flexibility to reduce propagation distances through antenna repositioning. Increasing $M_{\mathrm R}$ provides additional positive-semidefinite contributions to the FIM and can improve its conditioning through spatially diverse sensing observations. This relaxes the sensing-induced restrictions on the transmit configuration. {Here, for $M_\mathrm{R}=1$, $\mathbf r_{\mathrm{R},1,0} = [0, 0, 3]\trans$~m, while the transmit waveguide configuration remains unchanged.} For the proposed PASS, increasing $M_{\mathrm R}$ from one to two yields rate gains of approximately $149\%$ and $20\%$ at $\epsilon=0.01$ and $0.3$~m$^2$, respectively, highlighting the greater benefit of receive waveguide multiplicity under stringent sensing requirements.}

Fig.~\ref{fig:rate_vs_users_power} compares the average minimum user rate {\color{black}for different numbers of users/Tx waveguides} with $p_{\max}=25$ and $30$~dBm, {averaged over 100 Monte Carlo realizations}. Note that the $K(=M_\mathrm{T})$ transmit waveguides are evenly spaced along the y-axis, with spacing $\frac{8}{K-1}$ m, and thus become denser as $K$ increases. The minimum user rate decreases with $K$ across all schemes. {\color{black}This is attributed to the increased number of interfering streams, the sharing of a fixed transmit power budget among more users, and the greater likelihood of encountering a user with unfavorable channel conditions. Moreover, deploying more Tx waveguides within a fixed lateral span reduces their spatial separation, making interference suppression more challenging.} Increasing $p_{\max}$ improves performance {\color{black}by increasing the received signal power relative to noise and relaxing the sensing-induced restrictions on power allocation}. However, {\color{black}for the proposed PASS, the rate gain obtained by increasing $p_{\max}$ from $25$ to $30$~dBm decreases from approximately $35\%$ at $K=2$ to $13\%$ at $K=5$, suggesting a transition toward interference-limited operation. In this regime, increasing the transmit power strengthens both the desired and interfering signals, limiting the achievable SINR improvement.}

{Fig.~\ref{fig:service_region} evaluates the {\color{black}average} minimum user rate of the proposed PASS and benchmark schemes as a function of the deployment region length $D_x$ for $L_w=10$ and $15$~m, {averaged over 500 Monte Carlo realizations.} {\color{black}Increasing $D_x$ has two competing effects: it increases the potential spatial separation among users, facilitating interference suppression, but also increases propagation losses when users and targets lie beyond the waveguide coverage. These competing effects can explain the non-monotonic rate variation, particularly for $L_w=15$~m, where the proposed scheme achieves its highest rate at $D_x=20$~m. At larger $D_x$, propagation losses increasingly dominate. Extending $L_w$ from $10$ to $15$~m alleviates these losses by enlarging the feasible PA deployment region, yielding rate improvements of approximately $50.3\%$ and $21.3\%$ at $D_x=20$ and $50$~m, respectively. The non-monotonic behavior of some fixed PASS benchmarks can also be attributed to their sensitivity to the relative propagation phases, which vary with the user and target locations and cannot be controlled through power allocation alone.}}

Fig.~\ref{fig:rate_vs_NT} illustrates the average minimum user rate as a function of the number of transmit PAs $N_{\mathrm T}$ per waveguide, for {different numbers of receive PAs $N_{\mathrm R}$ and deployment region lengths $D_x$,} {averaged over 100 Monte Carlo realizations.} The performance of the proposed PA{\color{black}-}aided ISAC system improves monotonically {with {\color{black}$N_{\mathrm T}$, since additional Tx PAs provide greater flexibility to strengthen the desired channels, suppress inter-user interference, and illuminate the sensing target. Increasing $N_{\mathrm R}$ generally yields smaller rate gains, as the Rx PAs improve the sensing performance without directly affecting the communication channels. Unlike adding receive waveguides, adding Rx PAs does not provide independent sensing observations, since their signals are combined within the same waveguide.} Increasing $D_x$ from $10$ to $30$~m reduces the minimum user rate for all $N_{\mathrm T}$ values {\color{black}due to the increased propagation losses outside the waveguide coverage. The diminishing rate gains at larger $N_{\mathrm T}$ suggest that the available spatial degrees of freedom become increasingly sufficient for interference management under the considered system configuration}.}

\section{Conclusion}
\label{sec:conclusion}
This paper proposed a max{\color{black}--}min rate optimization problem for {\color{black}WDMA-based} PA{\color{black}-}aided ISAC {\color{black}systems} with multiple transmit and receive waveguides. Each user is assigned a dedicated transmit waveguide equipped with multiple PAs, while all transmit waveguides simultaneously illuminate a common sensing target. To address the non-convex problem of jointly optimizing PA positions and power allocation, {\color{black}an AO method combining PDD-based PA position optimization and bisection-based power allocation was developed to maximize the minimum user rate subject to the target localization CRB, transmit power, and physical PA deployment constraints. Simulation results demonstrate that PA position optimization provides the dominant rate improvement, while power allocation yields further gains. The proposed scheme substantially outperforms the fixed PASS and conventional antenna benchmarks. Additional receive waveguides are particularly beneficial under stringent sensing requirements, whereas longer waveguides help alleviate performance degradation in larger deployment regions.}

\appendices
\section{PA-Position Derivatives}
\label{app:position_gradients}

Using~\eqref{eq:tx_guided_phase_vector} and~\eqref{eq:tu_channel}, the effective communication-channel coefficient from the feed point of transmit waveguide $m$ to user $i$ can be expressed as
\begin{equation}
	u_{m,i} = \sum\nolimits_{q\in\mathcal N_{\mathrm T}} \bigl[\mathbf h_{\mathrm{TU},m,i}(\mathbf x_{\mathrm T,m})\bigr]_q \bigl[\mathbf v_{\mathrm T,m}(\mathbf x_{\mathrm T,m})\bigr]_q.
	\label{eq:communication_coefficient_sum}
\end{equation}
{\color{black}Since only the $n$-th summand depends on $x_{\mathrm T,m,n}$, applying the product rule yields}
\begin{multline}
	\frac{\partial u_{m,i}}{\partial x_{\mathrm T,m,n}}
	= \bigl[\mathbf h_{\mathrm{TU},m,i}(\mathbf x_{\mathrm T,m})\bigr]_n \bigl[\mathbf v_{\mathrm T,m}(\mathbf x_{\mathrm T,m})\bigr]_n \\
	\times \biggl[\biggl(-\frac{1}{d_{\mathrm{TU},m,i,n}}-j\beta\biggr)
	\frac{x_{\mathrm T,m,n}-x_{\mathrm U,i}}{d_{\mathrm{TU},m,i,n}}
	-j\beta_{g,\mathrm T}\biggr].
	\label{eq:communication_coefficient_derivative}
\end{multline}

{\color{black}For the sensing links, let $\chi_{\mathrm{TS},m,n}$ and $\chi_{\mathrm{SR},k,n}$ denote the contributions of the individual Tx and Rx PAs to the corresponding effective sensing coefficients, given by}
\begin{multline}
	\chi_{\mathrm{TS},m,n}
	\triangleq \frac{\sqrt{\eta}}{\sqrt{N_{\mathrm T}}d_{\mathrm{TS},m,n}}
	\exp\bigl[-j\beta d_{\mathrm{TS},m,n} \\
	-j\beta_{g,\mathrm T}(x_{\mathrm T,m,n}-x_{\mathrm T,m,0})\bigr],
	\quad \forall\,m\in\mathcal M_{\mathrm T},~\forall\,n\in\mathcal N_{\mathrm T},
	\label{eq:tx_sensing_element_response}
\end{multline}
{\color{black}and}
\begin{multline}
	\chi_{\mathrm{SR},k,n}
	\triangleq \frac{\sqrt{\eta}}{\sqrt{N_{\mathrm R}}d_{\mathrm{SR},k,n}}
	\exp\bigl[-j\beta d_{\mathrm{SR},k,n} \\
	-j\beta_{g,\mathrm R}(x_{\mathrm R,k,n}-x_{\mathrm R,k,0})\bigr],
	\quad \forall\,k\in\mathcal M_{\mathrm R},~\forall\,n\in\mathcal N_{\mathrm R}.
	\label{eq:rx_sensing_element_response}
\end{multline}
{\color{black}Thus, $a_m = \sum_{n\in\mathcal N_{\mathrm T}}\chi_{\mathrm{TS},m,n}$ and $b_k = \sum_{n\in\mathcal N_{\mathrm R}}\chi_{\mathrm{SR},k,n}$, where the function arguments are omitted for brevity.}

{\color{black}To derive the Tx and Rx PA position derivatives jointly, let $\chi$, $(x,y)$, $\beta_g$, and $d$ denote the generic PA contribution, horizontal PA coordinates, guided wavenumber, and PA-to-target distance, respectively. Define the distance derivatives}
{\color{black}
	\begin{equation}
		d_x \triangleq \frac{\partial d}{\partial x} = \frac{x-x_{\mathrm S}}{d},
		\,
		\mathbf d_{\xi} \triangleq \frac{\partial d}{\partial\boldsymbol\xi\trans}
		= \frac{1}{d}\begin{bmatrix}x_{\mathrm S}-x & y_{\mathrm S}-y\end{bmatrix}.
		\label{eq:generic_distance_derivatives_x}
	\end{equation}
}
{\color{black}Further, defining $q(d)\triangleq -1/d-j\beta$, $A_x\triangleq q(d)d_x-j\beta_g$, and $\mathbf A_{\xi}\triangleq q(d)\mathbf d_{\xi}$, we obtain}
\begin{equation}
	\frac{\partial\chi}{\partial x} = \chi A_x,
	\qquad
	\frac{\partial\chi}{\partial\boldsymbol\xi\trans} = \chi\mathbf A_{\xi}.
	\label{eq:generic_first_derivatives}
\end{equation}
{\color{black}Differentiating the first relation in~\eqref{eq:generic_first_derivatives} with respect to $\boldsymbol\xi$ yields}
\begin{equation}
	\frac{\partial^2\chi}{\partial x\,\partial\boldsymbol\xi\trans}
	= \chi\left(A_x\mathbf A_{\xi} + \frac{\partial A_x}{\partial\boldsymbol\xi\trans}\right),
	\label{eq:generic_mixed_derivative}
\end{equation}
where
{\color{black}
	\begin{equation}
		\frac{\partial A_x}{\partial\boldsymbol\xi\trans}
		= \frac{d_x}{d^2}\mathbf d_{\xi} + q(d)\frac{\partial d_x}{\partial\boldsymbol\xi\trans},
		\label{eq:generic_factor_derivative}
	\end{equation}
	and
	\begin{equation}
		\frac{\partial d_x}{\partial\boldsymbol\xi\trans}
		= -\frac{1}{d}\left(\begin{bmatrix}1 & 0\end{bmatrix}+d_x\mathbf d_{\xi}\right).
		\label{eq:generic_mixed_distance_derivative_x}
	\end{equation}
}

{\color{black}For a Tx PA coordinate $x_{\mathrm T,m,n}$, only $\chi_{\mathrm{TS},m,n}$ in $a_m$ depends on this variable. Differentiating~\eqref{eq:per_waveguide_sensing_jacobian} gives}
{\color{black}
	\begin{equation}
		\frac{\partial\mathbf D_m}{\partial x_{\mathrm T,m,n}}
		= \frac{\partial\chi_{\mathrm{TS},m,n}}{\partial x_{\mathrm T,m,n}}
		\frac{\partial\mathbf b}{\partial\boldsymbol\xi\trans} 
		+ \mathbf b\frac{\partial^2\chi_{\mathrm{TS},m,n}}{\partial x_{\mathrm T,m,n}\,\partial\boldsymbol\xi\trans}.
		\label{eq:tx_sensing_jacobian_derivative}
	\end{equation}
}
For every $m'\in\mathcal M_{\mathrm T}\setminus\{m\}$, $\partial\mathbf D_{m'}/\partial x_{\mathrm T,m,n}=\mathbf 0$.

{\color{black}Similarly, for an Rx PA coordinate $x_{\mathrm R,k,n}$, only $\chi_{\mathrm{SR},k,n}$ in $b_k$ depends on this variable. Let $\mathbf e_k\in\mathbb R^{M_{\mathrm R}}$ denote the $k$-th canonical basis vector. Then, $\forall m \in \mathcal M_{\mathrm T}$}
{\color{black}
	\begin{equation}
		\frac{\partial\mathbf D_m}{\partial x_{\mathrm R,k,n}}
		= \mathbf e_k\biggl(
		a_m\frac{\partial^2\chi_{\mathrm{SR},k,n}}{\partial x_{\mathrm R,k,n}\,\partial\boldsymbol\xi\trans}
		+\frac{\partial\chi_{\mathrm{SR},k,n}}{\partial x_{\mathrm R,k,n}}
		\frac{\partial a_m}{\partial\boldsymbol\xi\trans}
		\biggr).
		\label{eq:rx_sensing_jacobian_derivative}
	\end{equation}%
}%
{\color{black}The element-wise derivatives in~\eqref{eq:tx_sensing_jacobian_derivative} and~\eqref{eq:rx_sensing_jacobian_derivative} follow directly from~\eqref{eq:generic_first_derivatives} and~\eqref{eq:generic_mixed_derivative}.}

Finally, for any scalar PA position variable $\theta$, differentiating~\eqref{eq:average_fim} gives
{\color{black}
	\begin{multline}
		\frac{\partial\overline{\mathbf J}}{\partial\theta}
		= \frac{2L|\alpha|^2}{\sigma_{\mathrm R}^2} \\
		\times \sum\nolimits_{m\in\mathcal M_{\mathrm T}}p_m \Re\left\{
		\left(\frac{\partial\mathbf D_m}{\partial\theta}\right)\herm\mathbf D_m
		+\mathbf D_m\herm\frac{\partial\mathbf D_m}{\partial\theta}
		\right\}.
		\label{eq:fim_position_derivative}
	\end{multline}
}%
{\color{black}Since the argument of the real-part operator is Hermitian, $\partial\overline{\mathbf J}/\partial\theta$ is real and symmetric.}

\bibliographystyle{IEEEtran}
\bibliography{references}

\end{document}